\documentclass[aps,physrev,twocolumn,groupedaddress,superscriptaddress,nofootinbib]{revtex4-2}

\usepackage{graphicx}
\usepackage{dcolumn}
\usepackage{bm}
\usepackage{braket}
\usepackage{xcolor}
\usepackage{amsmath}
\usepackage{amssymb}
\usepackage{appendix}
\usepackage{natbib}
\usepackage{changes}

\setaddedmarkup{\textcolor{blue}{#1}}
\setdeletedmarkup{\textcolor{red}{\sout{#1}}}

\begin{document}

\title{Field-theoretic Description of Emergent Criticality around Quantum Spinodal Points}

\author{Chiao Wang}
\thanks{These authors contributed equally to this work.}
\affiliation{School of Physics, Peking University, Beijing, 100871, China}

\author{Fan Zhang}
\thanks{These authors contributed equally to this work.}
\affiliation{School of Physics, Peking University, Beijing, 100871, China}

\author{H. T. Quan}
\email{htquan@pku.edu.cn}
\affiliation{School of Physics, Peking University, Beijing, 100871, China}
\affiliation{Collaborative Innovation Center of Quantum Matter, Beijing 100871, China}
\affiliation{Frontiers Science Center for Nano-optoelectronics, Peking University, Beijing, 100871, China}

\date{\today}

\begin{abstract}
While recent theoretical advancements have shed light on the dynamics of first-order quantum phase transitions, linking microscopic lattice constraints to universal scaling behaviors remains a significant challenge. In this paper, we present a generalized field-theoretic approach to analyze emergent criticality near quantum spinodal points. By applying a continuum limit to microscopic models and dynamical constraints, we systematically construct effective two-order parameter Ginzburg-Landau density functionals. Our formalism relates dynamically restricted Hilbert subspaces to the static free-energy landscape. Near the spinodal point, adiabatic elimination of the fast primary order parameter exposes the critical behavior of the secondary order parameter. Multiple models are studied, including the one-dimensional tilted Ising model, the next-nearest-neighbor Ising model, and the Blume-Capel model. We use a combination of static~(finite-size scaling) and dynamical~(finite-time scaling) methods to test our predictions numerically. Our theory provides a powerful, dimension-independent toolkit for investigating metastability and critical phenomena in first-order quantum phase transitions.
\end{abstract}

\maketitle

\section{Introduction}

The study of phase transitions is a fundamental area in modern physics~\cite{sachdev2011book}, with a growing interest in elucidating the underlying mechanisms that govern first-order quantum phase transitions (FOQPTs). Despite advances in theoretical modeling of mean-field models~\cite{ikeda1979PoTP, gunton1978PRB, jung1990PRL, zhong2005PRL, zhong2017FP, Bapst2012JSP, kundu2023PRE, wu2025prl, Chen2026prl}, capturing the critical features of FOQPTs in more realistic short-range quantum systems remains a significant challenge~\cite{saito1978PTP, Binder1987RPP, Acharyya1995PRB, Chakrabarti1999RMP, Lo1999PRA, Scopa2018jsm, Zhang2025CPL, sun2026arxiv, pelissetto2017PRLa, pelissetto2023, Pelissetto2026PRE}. Beyond the mean-field paradigm, the lack of consensus regarding their nonequilibrium scaling behaviors highlights the urgent need for a universal framework.

Recent progress~\cite{zhang2026arxiv} has been made in this area with the development of a microscopic theory of FOQPT dynamics based on the notion of $(\Delta, R)$-metastability~\cite{yin2025PRX}. This framework identifies a critical point characterized by an emergent discrete translational symmetry. At this instability, the energy gap dynamically decouples a restricted Hilbert subspace; projecting the original Hamiltonian onto this isolated subspace reveals a genuine second-order quantum phase transition (SOQPT) and Kibble-Zurek scaling~\cite{Kibble1976jpa, Zurek1985nature, Dziarmaga2010AP}.

While our previous work~\cite{zhang2026arxiv} has been verified in specific paradigmatic models, a more general and universal approach is needed to capture the underlying physics. Field theory provides a mature mathematical framework for describing phase transitions (PTs). By formulating a microscopic system within a field-theoretic representation, it is possible to bypass the complexity of microscopic Hamiltonians and directly access the underlying universality classes and scaling laws, thereby facilitating a deeper understanding of FOQPTs~\cite{altland2010book, fradkin2013, goldenfeld2018book, Livi2025book}.

In this paper, we develop a field-theoretic framework around the quantum spinodal point. By taking the continuum limit of the original model and incorporating the dynamical constraints, we reproduce the emergence of symmetry, the effective SOQPT, and the corresponding universality classes. Crucially, this generalized framework yields new insights that our previous microscopic approach could not capture.
First, while earlier work emphasized the emergent criticality primarily as a dynamical phenomenon, our formulation reveals that this subspace restriction is fundamentally an intrinsic property of the high-energy spectrum, deeply rooted in the static free-energy landscape. Furthermore, we demonstrate that the original order parameter is slaved to the fluctuations of the emergent order parameter, allowing us to deduce its evolution laws and explain the scaling collapse of its dynamical peaks. Our field-theoretic approach provides a framework that can be extended to address different models and higher-dimensional scenarios. Thus, this work serves as an important extension of the previous microscopic theory~\cite{zhang2026arxiv}, reshaping the conventional understanding of FOQPT processes through a generalized field-theoretic lens.

The remainder of this paper is organized as follows. In Sec.~\ref{sec: framework and NN Ising}, we establish the field-theoretic framework around the quantum spinodal point using the one-dimensional tilted Ising model~\cite{Vodeb2025NP, Pelissetto2025prb, Pelissetto2025PRBb} as an example. We detail the incorporation of the dynamical constraint, the coarse-graining procedure, and the application of adiabatic elimination to derive the effective criticality. In Sec.~\ref{sec: numerical}, we test our theoretical predictions numerically by examining the finite-size scaling (FSS) of both the critical field and the ferromagnetic response, as well as the finite-time scaling (FTS) of the ferromagnetic susceptibility. Two more examples, the next-nearest-neighbor (NNN) Ising model and the Blume-Capel (BC) model, are provided in Appendix~\ref{app: more examples}. Finally, a discussion and conclusion are provided in Sec.~\ref{sec: discussion}.

\section{Field-Theoretic Framework at the Quantum Spinodal Point: The 1D Tilted Ising Model
\label{sec: framework and NN Ising}}

In this section, we propose the field-theoretic framework at the quantum spinodal point. We will demonstrate how the vanishing of the $(\Delta, R)$-metastability at the quantum spinodal point imposes a dynamical constraint. By transforming this microscopic picture into a coarse-grained continuous field theory, we can eliminate the non-critical degrees of freedom and explicitly derive the effective criticality.

To make our presentation concrete and transparent, we employ the one-dimensional tilted quantum Ising model as a paradigmatic example. The corresponding Hamiltonian reads:
\begin{equation}
    H_0 = -J \sum_j \sigma_j^z \sigma_{j+1}^z - h_z \sum_j \sigma_j^z - h_x \sum_j \sigma_j^x,
\end{equation}
where $J$ stands for the ferromagnetic coupling strength, $h_z$ and $h_x$ denote the longitudinal and transverse magnetic fields respectively, and $\sigma_j^{x,z}$ are the standard Pauli matrices acting on site $j$.

\subsection{Quantum Spinodal and Dynamical Constraint}

\begin{figure}
    \centering
    \includegraphics[width=1.0\linewidth]{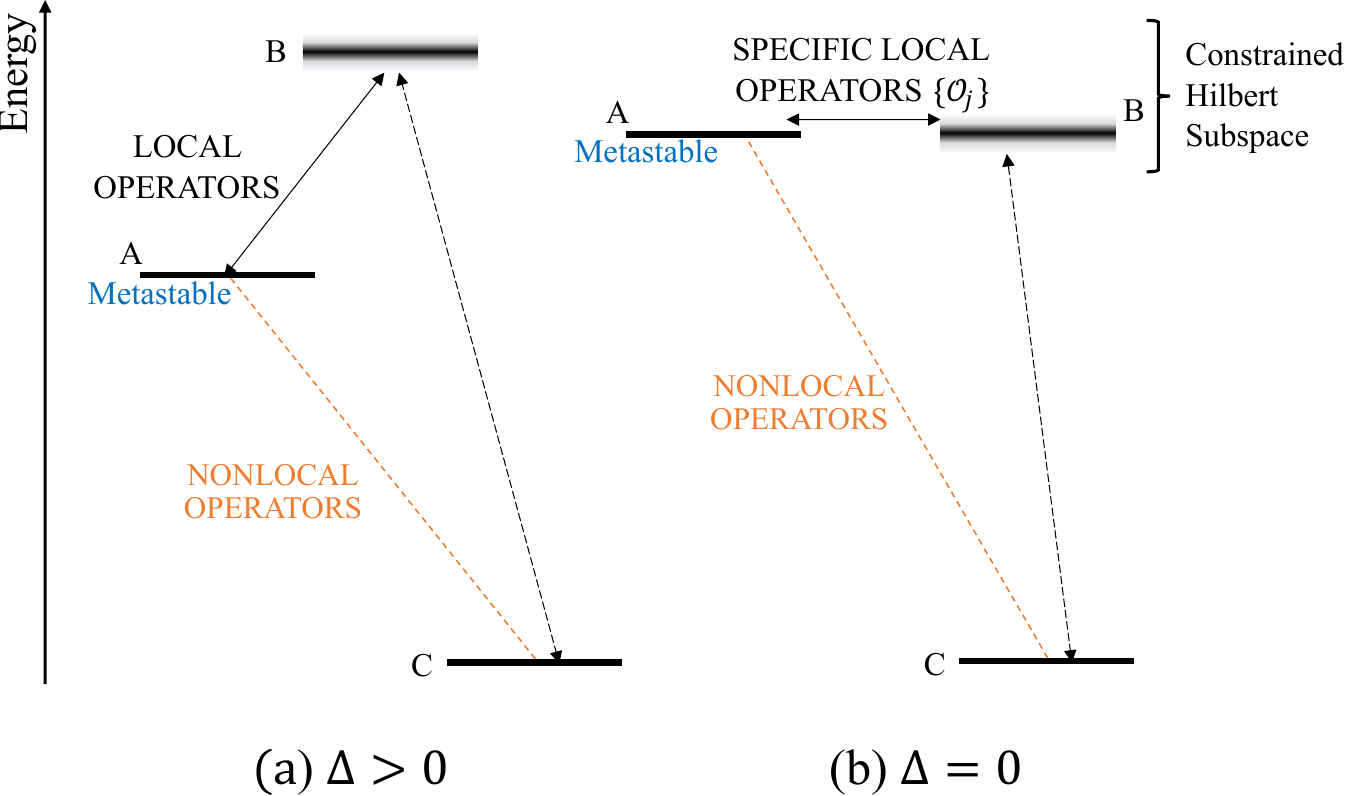}
    \caption{Schematic diagram of the quantum spinodal point and the emergent constrained Hilbert subspace.
    (a) In the $(\Delta, R)$-metastable regime ($\Delta > 0$), the system is trapped in a metastable state A. Relaxing to the true ground state C requires macroscopic, nonlocal operators. Applying local operators generates excitations (state B) that cost a finite energy penalty $\Delta$. The blurred band of state B emphasizes that the locally excited state is not necessarily an exact energy eigenstate.
    (b) At the quantum spinodal point ($\Delta = 0$), the metastability barrier vanishes for a specific set of local operators $\{\mathcal{O}_j\}$. This set of operators generates a manifold of zero-energy excitations that are energetically degenerate with the metastable background. Consequently, the finite energy gap for transitions to states outside this manifold dynamically decouples a constrained Hilbert subspace.}
    \label{fig: quantum_spinodal_sketch}
\end{figure}

Before proceeding to the coarse-graining procedure, we briefly summarize the microscopic mechanism of the emergent criticality around the spinodal point. For a detailed derivation of the key concepts and rigorous definitions, we refer readers to the previous work~\cite{zhang2026arxiv} or Appendix~\ref{app: quantum metastbility} of this paper.

The stability of the metastable state of a system undergoing a FOQPT can be characterized by the notion of $(\Delta, R)$-metastability~\cite{yin2025PRX}. As illustrated in Fig.~\ref{fig: quantum_spinodal_sketch}(a), a quantum state is considered $(\Delta, R)$-metastable if any local operator with a spatial support size up to $R$ raises the mean energy of the system by at least a finite penalty $\Delta > 0$,
\begin{equation}
    \braket{H(\lambda)}_{ \left( \mathcal{O}-\braket{\mathcal{O}}_{\ket{\psi}} \right) \ket{\psi}}-\braket{ H(\lambda)}_{\ket{\psi}} \geq \Delta.
\end{equation}
Here, $H(\lambda)$ is the system's Hamiltonian parameterized by a control protocol $\lambda$, and $\ket{\psi}$ represents the metastable state. The operator $\mathcal{O}$ denotes a generic local operator of size up to $R$, with $\braket{\mathcal{O}}_{\ket{\psi}} \equiv \bra{\psi} \mathcal{O} \ket{\psi} / \langle\psi|\psi\rangle$. Thus, the state $(\mathcal{O}-\braket{\mathcal{O}}_{\ket{\psi}})\ket{\psi}$ represents a local excitation generated by $\mathcal{O}$. This inequality implies that creating such a local excitation on top of the metastable background requires an energy cost of at least $\Delta$.

The quantum spinodal point is defined as the parameter threshold where this metastability barrier vanishes ($\Delta = 0$) for a certain $R$. At this critical instability, a specific set of local excitations costs zero mean energy, rendering them energetically degenerate with the metastable background [Fig.~\ref{fig: quantum_spinodal_sketch}(b)].

Crucially, while isolated local excitations cost zero energy at the spinodal point, creating multiple excitations in close proximity incurs a finite energy penalty due to the finite interaction range of the original Hamiltonian. This finite energy gap hinders transitions to states outside the zero-energy cost manifold, dynamically decoupling a restricted Hilbert subspace. Within this subspace, the system is subjected to a dynamical constraint that forbids closely packed excitations, analogous to the Rydberg blockade mechanism.

To make this concrete, let us consider the one-dimensional tilted quantum Ising model. We assume the system is initially prepared in the fully polarized all-down ferromagnetic state $\ket{\downarrow\downarrow\cdots\downarrow}$ at a negative value of the longitudinal field $h_z$, and is then driven across the FOQPT process by varying $h_z$. As the field reaches the quantum spinodal point $h_z^\text{sp} = 2J$, the energy cost of flipping a single spin from down to up vanishes. However, because of the ferromagnetic coupling $J$, flipping two adjacent spins simultaneously is off-resonant due to the energy decrease. 

Therefore, at the spinodal point, the dynamically constrained Hilbert subspace allows for isolated up spins but forbids any adjacent up spins. In this restricted subspace, the maximally excited configurations are the two staggered patterns (or Neel states), $\ket{\uparrow\downarrow\uparrow\downarrow\cdots}$ and $\ket{\downarrow\uparrow\downarrow\uparrow\cdots}$. These competing configurations signal an emergent $\mathbb{Z}_2$ order within the constrained subspace that spontaneously breaks the original one-site translational symmetry. The effective Hamiltonian governing the dynamics within this isolated manifold is a PXP-type model. As the system is continuously driven across the spinodal point, quantum fluctuations drive a phase transition where this emergent $\mathbb{Z}_2$ symmetry is spontaneously broken. This symmetry-breaking process manifests as a genuine effective SOQPT embedded within the metastable sector. Consequently, the nonequilibrium dynamics in the vicinity of the spinodal point are dominated by this hidden criticality with the (1+1)D Ising universality class.

To capture this dynamical constraint within a framework suitable for continuous field-theoretic expansion, we can model this restriction by introducing an effective repulsive interaction that penalizes adjacent excitations. This effective constraint Hamiltonian can be phenomenologically written as:
\begin{equation}
    H_\text{constraint} = \frac{U}{4} \sum_j (1+\sigma_j^z)(1+\sigma_{j+1}^z),
\end{equation}
where $U$ represents a scale of energy penalty (the energy gap to the forbidden subspace). This term contributes an energy penalty of $U$ if and only if two adjacent spins are simultaneously excited. By incorporating $H_\text{constraint}$ into the original microscopic model, we can analytically translate the Hilbert subspace restriction into a macroscopic field-theoretic description.

\subsection{Coarse-Graining}
The continuum limit provides a standard framework for describing macroscopic critical phenomena in microscopic lattice models. To construct a continuum field theory for the quantum spin model, we first apply the quantum-to-classical mapping and then coarse-grain the resulting classical model using the Bragg-Williams approximation~\cite{bragg1934RoyalSocietyOfLondonSecA}. According to the quantum-to-classical mapping~\cite{suzuki1976PTP}, an $n$-dimensional quantum many-body system can be formally mapped onto an $(n+1)$-dimensional classical statistical mechanics model. Through this mapping, the discrete quantum Pauli operators are replaced by commuting classical spin variables, while the transverse field $h_x$, which serves as the driver of quantum fluctuations, effectively acts as the interaction strength of the imaginary time direction in the classical counterpart.

Mathematically, the transition from a discrete lattice to a continuous field theory can be rigorously executed using the Hubbard-Stratonovich (H-S) transformation. This procedure decouples the interacting spins by introducing auxiliary continuous fields, ultimately integrating out the microscopic degrees of freedom to yield a Ginzburg-Landau-type free energy functional. However, from a more physical and intuitive perspective, we can achieve this coarse-graining by directly relaxing the discrete spin variables into continuous field variables. To penalize unphysical spin lengths and correctly reflect the original discrete nature of the system, an extra entropic energy must be introduced~\cite{Livi2025book, sachdev2011book, huang2008book}. In the thermodynamic picture, this entropic energy corresponds precisely to the $-TS$ component of the free energy $F = U - TS$. Microscopically, this entropic energy is evaluated using the Shannon entropy formula,
\begin{align}
    S_{\mathrm{loc}} &= -k_B \sum_\alpha p_\alpha \ln p_\alpha, \\
    V_{\mathrm{loc}} &= -T S_{\mathrm{loc}} = k_B T \sum_\alpha p_\alpha \ln p_\alpha,
\end{align}
based on the local probability distributions $\{ p_\alpha \}$ of the spin states. Here, $S_{\mathrm{loc}}$ is the local entropy and $V_{\mathrm{loc}}$ is the entropic energy, which is the contribution of $S_{\mathrm{loc}}$ to the free energy.

It should be clarified that the free energy functional constructed via this local entropy approach is not strictly identical to that derived from the H-S transformation. Rigorously, the single-site generating functional derived from the auxiliary fields in the H-S transformation and the pure local information entropy expressed by the state variables are, in fact, dual to each other, connected through a Legendre transformation. Our physical approach, namely the Bragg-Williams approximation~\cite{bragg1934RoyalSocietyOfLondonSecA}, averages spins over a mesoscopic local region, thereby constructing a continuum field theory from the discrete lattice model. This physical approximation bypasses certain mathematical subtleties in the H-S transformation such as complex measure problems, and is widely used in physical applications. The resulting field theory shares a nearly identical algebraic form with the exact H-S result and retains all essential characteristics of the system, including its fundamental symmetries and symmetry-breaking patterns~\cite{Livi2025book, sachdev2011book, huang2008book}. A more detailed discussion is provided in Appendix~\ref{app: coarse-graining}.

With this general theoretical foundation, we now apply this coarse-graining procedure specifically to the one-dimensional tilted quantum Ising model. Under the quantum-to-classical mapping, the original discrete quantum Hamiltonian and the dynamical constraint are cast into a classical statistical mechanics form, where the Pauli operators are replaced by classical spin variables $S_j$. The original unconstrained Hamiltonian and the effective constraint Hamiltonian are respectively given by
\begin{align}
    &H_0 = -\epsilon J \sum_{\braket{ij}_x} S_i S_{j} - K_\tau \sum_{\braket{ij}_\tau} S_i S_{j} - \epsilon h_z \sum_j S_j, \label{eq: H0_NNising_cl} \\
    &H_\text{constraint} = \frac{\epsilon U}{4} \sum_{\braket{ij}_x} (1+S_i)(1+S_{j}),
\end{align}
where $\epsilon$ is the size of the time slice when taking the quantum-to-classical mapping, $K_\tau = -\frac{1}{2} \ln \tanh(\epsilon h_x)$. $\braket{ij}_x$ and $\braket{ij}_\tau$ refer to the nearest neighbors in the real space direction and imaginary time direction, respectively. The partition function of this classical system is $\sum_{ \{ S_j \} } e^{-(H_0+H_\text{constraint})}$, which means that we have effectively chosen $k_B T = 1$ when writing $H_0$ and $H_\text{constraint}$ in this form~\cite{suzuki1976PTP}.

To fully capture the macroscopic behavior and the underlying symmetries of the system, we introduce two distinct continuous field variables: a ferromagnetic magnetization field $m(x)$ (continuum limit of $S_j$), and a staggered magnetization field $\phi(x)$ (continuum limit of $(-1)^j S_j$). We decompose the local continuous spin variable as
\begin{equation}
    S_j \approx m(x_j) + e^{iQ \cdot x_j} \phi(x_j),
\end{equation}
where $Q = (\pi, 0)$ is the staggered ordering wavevector, which has a value of $\pi$ in the real space direction. In standard studies of ferromagnetic-paramagnetic phase transitions, the staggered mode $\phi$ is typically omitted. In our framework, however, this typically suppressed mode is essential for capturing the emergent staggered configurations when the system is driven through the quantum spinodal point.

The entropic energy, originating from
\begin{equation}
    V_{\mathrm{loc}} = k_B T \left(\frac{1+S_j}{2} \ln \frac{1+S_j}{2} + \frac{1-S_j}{2} \ln \frac{1-S_j}{2}\right),
\end{equation}
is conventionally expanded in powers of the continuous spin variable as~\cite{zhong2017FP, Politi2017book}
\begin{equation}
    V_{\mathrm{loc}} = \frac{a_0}{2}S_j^2 + \frac{b_0}{4}S_j^4,
\end{equation}
with the field-independent constant omitted. We coarse-grain the unconstrained Hamiltonian $H_0$ by substituting the field decomposition into the nearest-neighbor interaction. In the continuum limit, a spatial gradient expansion of this interaction generates the bulk terms $-\epsilon J (m^2 - \phi^2)$ and $-K_\tau (m^2 + \phi^2)$ for the real space direction and the imaginary time direction, respectively, along with the kinetic gradient terms that capture spatial fluctuations. By summing the entropic energy $V_{\mathrm{loc}}$ over adjacent sites within a unit cell and combining it with this expanded interaction, we obtain the standard unconstrained free energy density functional $f_0(m, \phi)$:
\begin{equation}
\begin{aligned}
    f_0(m, \phi) = &c_{mx}(\nabla m)^2 +c_{m\tau} (\partial_\tau m)^2 \\
    &+ c_{\phi x}(\nabla \phi)^2 +c_{\phi\tau} (\partial_\tau \phi)^2 \\
    &+ \frac{r_m}{2} m^2 + \frac{u}{4} m^4 - \epsilon h_z m \\
    &+ \frac{r_\phi}{2} \phi^2 + \frac{u}{4} \phi^4 + \frac{3u}{2} m^2 \phi^2,
\end{aligned}
\end{equation}
where $c_{mx}$, $c_{m\tau}$, $c_{\phi x}$, and $c_{\phi\tau}$ denote the stiffness coefficients for the spatial gradient terms, and $u$ is the coupling strength. Here, the mass coefficients are given by $r_m \propto a_0 - 2K_\tau - 2 \epsilon J$ and $r_\phi \propto a_0 - 2K_\tau + 2\epsilon J$. Because of the ferromagnetic coupling $J>0$, the mass of the staggered field is significantly larger than that of the ferromagnetic field ($r_\phi \gg r_m$). Consequently, the staggered fluctuations $\phi$ are penalized and suppressed in the unconstrained regime. This explains why the standard ferromagnetic transition in this model is typically described solely by an effective $m^4$ scalar field theory. Note that these coefficients are ill-defined in the continuous limit $\epsilon \to 0$; a more rigorous derivation is provided in Appendix~\ref{app: rigorous coarse-graining}.

The critical role of the quantum spinodal point manifests when we incorporate the dynamical constraint $H_\text{constraint}$. Substituting the field decomposition into the local constraint term yields:
\begin{equation}
    (1+S_j)(1+S_{j+1}) \approx 1 + 2m + (m^2 - \phi^2).
\end{equation}
Multiplying this expansion by $\epsilon U/4$ and adding it to $f_0$, we obtain the total constrained free energy density $f(m, \phi)$. The constraint shifts the effective longitudinal field to $\epsilon\tilde{h}_z = \epsilon h_z - \epsilon U/2$ and increases the effective ferromagnetic mass $\tilde{r}_m = r_m + \epsilon U/2$ which penalizes ferromagnetic excitations. Crucially, it also introduces a negative mass correction to the staggered field ($\tilde{r}_\phi = r_\phi - \epsilon U/2$). This negative mass renormalization alters the critical mode of the system by lowering the relative energy cost of the staggered order $\phi$. Absorbing these corrections, the total effective free energy density governing the constrained system is formulated as
\begin{equation}
\begin{aligned}
    f(m, \phi) = &c_{mx}(\nabla m)^2 +c_{m\tau} (\partial_\tau m)^2 \\
    &+ c_{\phi x}(\nabla \phi)^2 +c_{\phi\tau} (\partial_\tau \phi)^2 \\
    &+ V_\text{eff}(m) + \frac{1}{2}\tilde{r}_\phi \phi^2 + \frac{u}{4} \phi^4 + \frac{3u}{2} m^2 \phi^2,
\end{aligned}
\end{equation}
where $V_\text{eff}(m) = \frac{\tilde{r}_m}{2} m^2 + \frac{u}{4} m^4 - \tilde{h}_z m$ is the background potential of ferromagnetic magnetization.

\subsection{Adiabatic Elimination and Effective Criticality}

With the total constrained free energy density $f(m, \phi)$ established, we now seek the effective field theory that governs the emergent critical behavior. In the vicinity of the spinodal point, the ferromagnetic magnetization $m$ is non-critical. 
We therefore treat $m$ as a fast variable that follows the slowly varying staggered field. In this adiabatic elimination approximation, we eliminate $m$ at the level of free-energy minimization by imposing~\cite{plummer2022PRM, galam1998PRB}
\begin{equation}
    \frac{\partial f}{\partial m} = 0.
\end{equation}

Neglecting the spatial gradient of $m$ for the ferromagnetic background, the extremum condition yields
\begin{equation}\label{eq: m_extremum nn ising}
    \tilde{r}_m m + u m^3 - \tilde{h}_z + 3u m \phi^2 = 0.
\end{equation}
When the system approaches the emergent critical point, the staggered order parameter $\phi$ is small. We can thus treat $m$ as a function of $\phi$ and perform a perturbative expansion around the ferromagnetic background magnetization $m_0$. Here, $m_0$ is defined as the solution to the unperturbed state, satisfying
\begin{equation}
    \tilde{r}_m m_0 + u m_0^3 = \tilde{h}_z.
\end{equation}
Writing
\begin{equation}
    m(\phi) = m_0 + \delta m(\phi),
\end{equation}
we substitute this into Eq.~(\ref{eq: m_extremum nn ising}) and retain terms up to linear order in $\phi^2$. The response of the ferromagnetic magnetization to the staggered fluctuations is found to be
\begin{equation}\label{eq: delta_m nn ising}
    \delta m \approx - \frac{3u m_0}{\tilde{r}_m + 3u m_0^2} \phi^2.
\end{equation}

This analytical relation shows that the ferromagnetic magnetization is not a static background, but a dynamic variable slaved to the staggered fluctuations. As the staggered order $\phi$ emerges, it suppresses the ferromagnetic order $m$ through the positive cross-coupling.

By substituting Eq.~(\ref{eq: delta_m nn ising}) back into the total free energy density $f(m, \phi)$ to eliminate $m$, we arrive at a purely $\phi$-dependent effective Ginzburg-Landau functional:
\begin{equation}
    f_\text{eff}(\phi) = c_{\phi x}(\nabla \phi)^2 +c_{\phi\tau} (\partial_\tau \phi)^2 + \frac{1}{2} r_{\phi, \text{eff}} \phi^2 + \frac{1}{4} u_{\phi, \text{eff}} \phi^4,
\end{equation}
where $r_{\phi, \text{eff}} = \tilde{r}_\phi + 3u m_0^2$ is the renormalized effective mass coefficient for the staggered field, and $u_{\phi,\mathrm{eff}} = u - {18u^2 m_0^2}/({\tilde{r}_m + 3u m_0^2})$ is the renormalized interaction strength.

This $\phi^4$ effective field theory explicitly demonstrates that the phase transition embedded within the dynamically constrained subspace belongs to the (1+1)D Ising universality class, characterized by the spontaneous breaking of the emergent $\mathbb{Z}_2$ discrete symmetry. Furthermore, this conclusion can be straightforwardly generalized to higher-dimensional Ising models, indicating that the universality class of the effective SOQPT around the spinodal point is identical to that of the standard SOQPT in the original unconstrained model.

\section{Numerical Verification
\label{sec: numerical}}

To test our field-theoretic predictions, we perform extensive numerical simulations on the one-dimensional tilted quantum Ising model. We employ exact diagonalization (ED) to extract the static properties of the isolated metastable subspace across various system sizes $N$. Furthermore, we utilize numerical methods for quantum dynamics to investigate the nonequilibrium scaling behaviors. The numerical verification is structured into three distinct aspects: the emergent criticality of the staggered field, the scaling of the ferromagnetic background field obtained from the adiabatic elimination, and the finite-time scaling of the driven dynamics.

\subsection{Emergent Criticality via Finite-Size Scaling}

\begin{figure}
    \centering
    \includegraphics[width=1.0\linewidth]{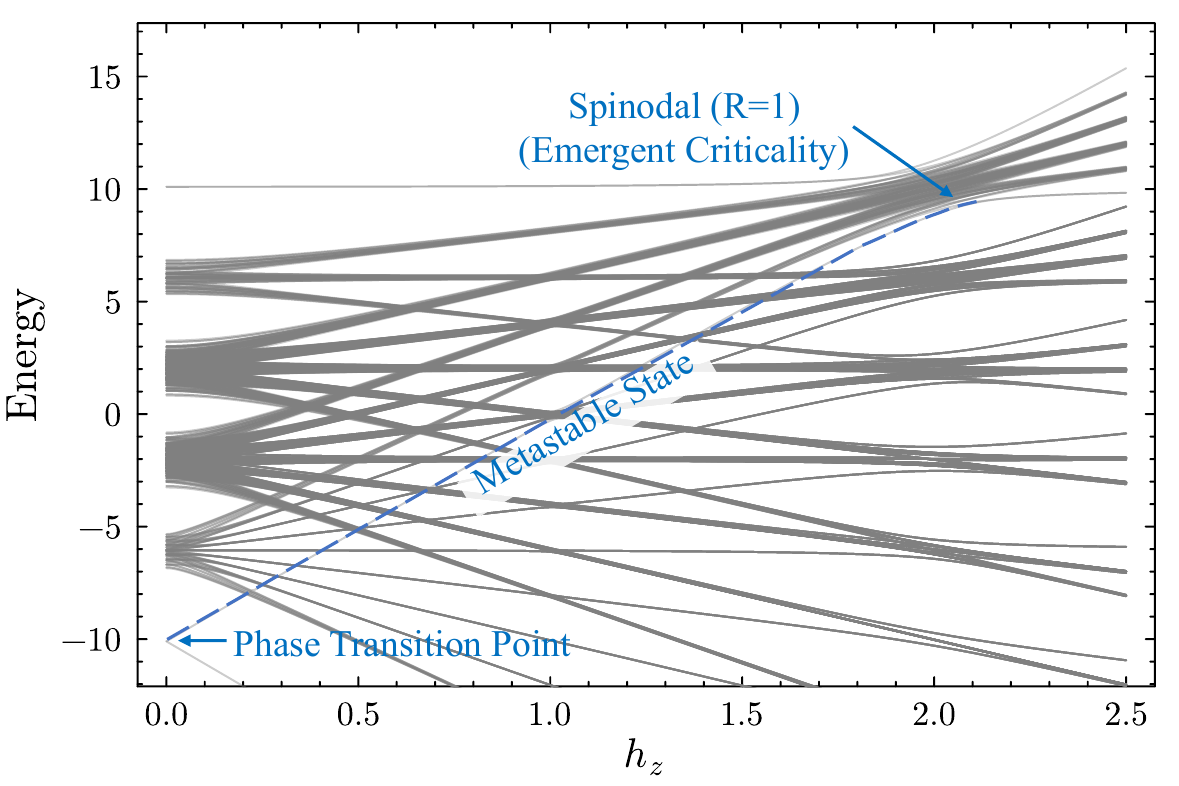}
    \caption{The full energy spectrum of the one-dimensional tilted quantum Ising model ($N=10$, $J=1$, $h_x=0.2$, PBC), plotted as a function of the longitudinal field $h_z$. The blue dashed line traces the trajectory of the metastable state. Originating from the true ground-state phase transition point at $h_z = 0$, the metastable branch steeply ascends into the high-energy spectrum. Near the quantum spinodal point, it hybridizes with a macroscopic number of excited states to form a dense energy cluster. This isolated high-energy manifold dynamically decouples from the rest of the spectrum and uniquely hosts the SOQPT.}
    \label{fig: energy spectrum}
\end{figure}

\begin{figure*}
    \centering
    \includegraphics[width=1.0\linewidth]{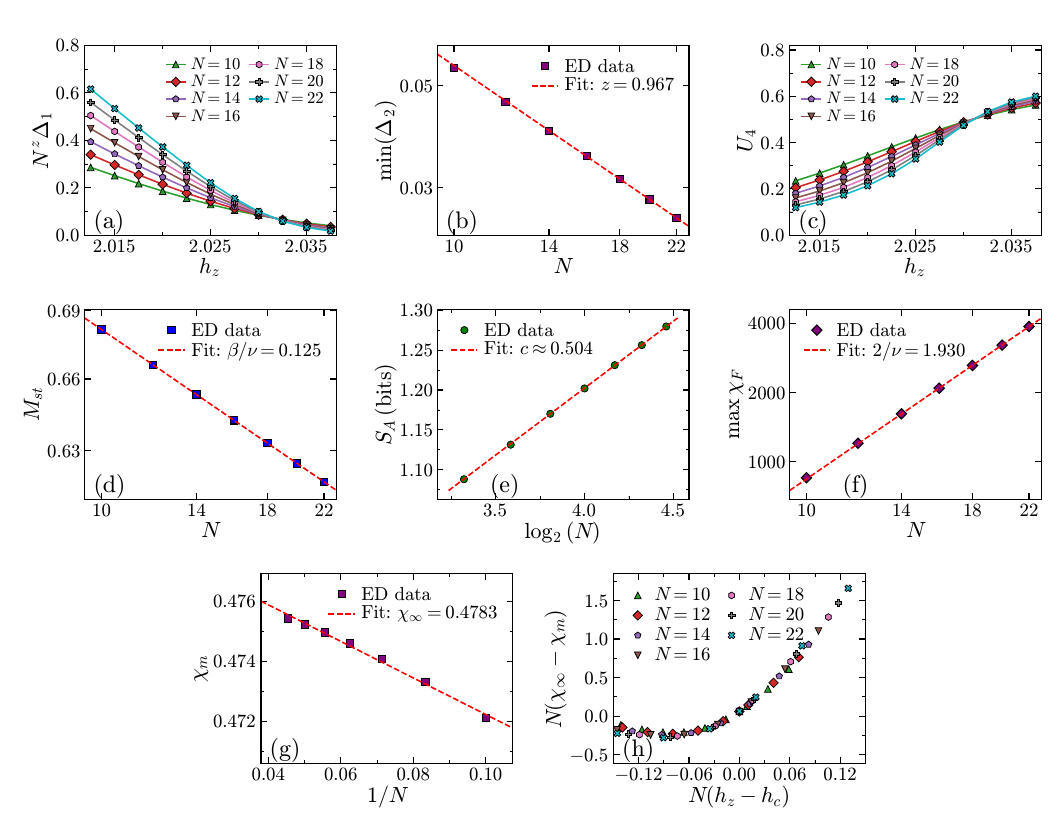}
    \caption{Static FSS verification of the emergent criticality and the predictions of adiabatic elimination. All data are extracted from the dynamically isolated metastable subspace of the one-dimensional tilted quantum Ising model ($h_x=0.05$, $J=1$, PBC), calculated by the ED method.
    (a, c) Determination of the emergent SOQPT. The scaled energy gap $N^z \Delta_1$ (a) and the staggered Binder cumulant $U_4$ (c) exhibit scale-invariant universal crossings at $h_z^c \approx 2.032$.
    (b, d, e, f) FSS of the critical staggered mode at $h_z^c$ verifying the (1+1)D Ising universality class. The scalings of the minimum energy gap $\min(\Delta_2)$ (b), the staggered order parameter $M_{st}$ (d), the half-chain entanglement entropy $S_A$ (e), and the maximum fidelity susceptibility $\max \chi_F$ (f) yield critical exponents $z \approx 0.967$, $\beta/\nu \approx 0.125$, $c \approx 0.504$, and $2/\nu \approx 1.930$, respectively, in agreement with theoretical expectations (where finite-size corrections account for the slight deviations).
    (g, h) Verification of the magnetization scaling predicted by adiabatic elimination.
    (g) The ferromagnetic susceptibility $\chi_m$ at $h_z^c$ follows a $1/N$ linear dependence, extrapolating to a massive background $\chi_\infty \approx 0.478$.
    (h) Data collapse of the rescaled susceptibility $N(\chi_\infty - \chi_m)$ plotted against the scaled longitudinal field $N(h_z - h_c)$, verifying the scaling functional form described in Eq.~(\ref{eq: chim fss scaling_nn ising}).}
    \label{fig: fss nn ising}
\end{figure*}

We first focus on the static properties of the dynamically constrained subspace. According to our effective $\phi^4$ theory, the staggered magnetization $\phi$ is the genuine critical mode driving the emergent SOQPT, which should belong to the (1+1)D Ising universality class. To numerically verify this prediction, we employ ED to map out the full energy spectrum of the system and isolate the relevant physical states driving this transition.

As illustrated in Fig.~\ref{fig: energy spectrum} for a representative system ($N=10$, $h_x=0.2$, and $J=1$ with periodic boundary conditions (PBC)), the metastable state continuously evolves from the true ground state at the primary phase transition point and steeply ascends into the high-energy spectrum. Around the quantum spinodal point, this metastable branch encounters a macroscopic number of highly excited states, forming a distinct and dense energy cluster. This highly degenerate manifold constitutes the dynamically constrained Hilbert subspace.

Crucially, the effective SOQPT is fundamentally governed by the low-energy physics within this decoupled metastable manifold. To obtain the properties of the emergent SOQPT, we focus on tracking the lowest few energy levels and their corresponding exact eigenvectors originating from this specific metastable branch. By evaluating the relevant intra-cluster energy gaps and physical observables for these lowest-lying states across different system sizes $N$, we perform standard finite-size scaling analyses to pinpoint the critical point and identify the underlying universality class.

For the (1+1)D Ising universality class, the critical exponents are precisely known: the dynamical exponent $z=1$, the correlation length exponent $\nu=1$, and the order parameter exponent $\beta=1/8$. Additionally, the conformal field theory (CFT) predicts a central charge $c=1/2$~\cite{onsager1944PhyRev, yang1952PhyRev, belavin1984NuclearPhyB}. As shown in Fig.~\ref{fig: fss nn ising}(a) and (c), the true effective critical point is pinpointed at $h_z^c \approx 2.032$ for $h_x = 0.05$ by the scale-invariant crossing of the energy gaps $N^z \Delta_1$ and the Binder cumulant $U_4 = 1 - \langle \hat{S}_\text{st}^4 \rangle / (3\langle \hat{S}_\text{st}^2 \rangle^2)$. Here, $\Delta_j$ is the energy gap between the ground state and the j-th excited state of the cluster. $\hat{S}_\text{st} = \frac{1}{N}\sum_j (-1)^j \sigma_j^z$ is the operator of the staggered order parameter. $h_z^c$ noticeably deviates from the classical spinodal point ($h_z^\text{sp} = 2$), which is consistent with the conclusions in previous work.

At this precise critical point $h_z^c$, we evaluate the FSS of multiple observables [Fig.~\ref{fig: fss nn ising}(b, d-f)]. The minimum energy gap within the cluster scales as $\min(\Delta_2) \propto N^{-z}$, yielding a fitted exponent of $z = 0.967 \approx 1$. The staggered magnetization order parameter exhibits the expected power-law decay, $M_{st} = \sqrt{\langle \hat{S}_\text{st}^2 \rangle} \propto N^{-\beta/\nu}$, from which we extract $\beta/\nu \approx 0.125$ (compared to the exact value $0.125$). Additionally, by tracing out half of the system, the half-chain entanglement entropy follows the CFT prediction $S_A = -\text{Tr}(\rho_A \log_2 \rho_A) \sim \frac{c}{3} \log_2 N$, yielding an extracted central charge of $c = 0.504 \approx 0.5$. Concurrently, the maximum fidelity susceptibility, defined as $\chi_F = -2 \ln|\langle \psi(h_z) | \psi(h_z+\delta h_z) \rangle| / (\delta h_z)^2$, diverges as $\max \chi_F \propto N^{2/\nu}$, giving $2/\nu = 1.930 \approx 2$. The slight deviations of these numerical extractions from the exact theoretical expectations may be attributed to finite-size effects associated with the relatively small system sizes ($N \le 22$) accessible via ED. All these numerical extractions are in agreement with the (1+1)D Ising universality, supporting the $\phi^4$ core of our field-theoretic framework.

\subsection{Scaling of the Non-Critical Magnetization}

The adiabatic elimination yields the magnetization response in Eq.~(\ref{eq: delta_m nn ising}), which shows the ferromagnetic magnetization $m$ is not an independent critical mode but a fast variable slaved to the staggered fluctuations $\phi$. This distinction determines the FSS behavior of its associated ferromagnetic susceptibility $\chi_m$ (defined via spatial magnetization fluctuations).

In the field-theoretic continuum limit, the ferromagnetic static susceptibility is defined by the spatial integral of the magnetization fluctuations across the whole space. Substituting the adiabatic response relation $m(x) \approx m_0 - \lambda \phi^2(x)$ (where $\lambda = 3u m_0 / (\tilde{r}_m + 3u m_0^2)$) into this definition, the susceptibility is intrinsically governed by the correlation of the staggered field:
\begin{equation} \label{eq: chim_field_theory}
\begin{aligned}
    \chi_m &\propto \int \text{d}x \left[ \langle m(x) m(0) \rangle - \langle m \rangle^2 \right] \\
           &= \lambda^2 \int \text{d}x \left[ \langle \phi^2(x) \phi^2(0) \rangle - \langle \phi^2 \rangle^2 \right].
\end{aligned}
\end{equation}
In the framework of the (1+1)D Ising CFT, the composite operator $\phi^2(x)$ corresponds to the energy density operator $\epsilon(x)$, whose two-point correlation function decays universally as $\langle \epsilon(x) \epsilon(0) \rangle \sim 1/x^2$. Because the prefactor $\lambda^2$ acts solely as a non-critical macroscopic constant, the ferromagnetic susceptibility essentially scales as the spatial integral of this correlation from the short-range lattice cutoff $a$ to the correlation length $\xi$:
\begin{equation} \label{eq: correlation_integral}
    \chi_m \propto \int_a^\xi \frac{1}{x^2} \text{d}x = \left[ -\frac{1}{x} \right]_a^\xi = \frac{1}{a} - \frac{1}{\xi}.
\end{equation}
In this expression, the short-distance contribution $1/a$ yields a dominant, non-universal bulk background term $\chi_\infty(h_z)$. The second term, $-1/\xi$, governs the universal scaling correction. In the static FSS scenario, the correlation length at the critical point is cut off by the system size ($\xi \sim N$), leading to a finite-size correction that is proportional to $1/N$. Therefore, extending this to the standard FSS ansatz for a massive observable slaved to a critical mode, the ferromagnetic susceptibility can be formulated as:
\begin{equation} \label{eq: chim fss scaling_nn ising}
    \chi_m(N, h_z) = \chi_\infty(h_z) - \frac{1}{N} \mathcal{G}\left( (h_z - h_c)N^{1/\nu} \right),
\end{equation}
where $\mathcal{G}(x)$ is a universal scaling function. At the critical point ($h_z = h_c$), the scaling function reduces to a size-independent constant $c_0 \equiv \mathcal{G}(0)$, leading to a linear relation:
\begin{equation} \label{eq: chim scaling}
    \chi_m(N, h_c) = \chi_\infty(h_c) - \frac{c_0}{N}.
\end{equation}

To verify this field-theoretic derivation numerically, we map the continuous spatial integral onto the discrete lattice model. Defining the global ferromagnetic magnetization operator as $\hat{S}_\text{fm} = \frac{1}{N}\sum_j \sigma_j^z$, the corresponding static susceptibility computed in our ED framework is given by:
\begin{equation}
    \chi_m(N) = N \left( \langle \hat{S}_\text{fm}^2 \rangle - \langle \hat{S}_\text{fm} \rangle^2 \right),
\end{equation}
where the expectation values are evaluated over the exact eigenvectors of the isolated metastable lowest state.

As depicted in Fig.~\ref{fig: fss nn ising}(g), our ED results successfully trace the $1/N$ linear dependence predicted by Eq.~(\ref{eq: chim scaling}), yielding an extrapolated bulk background susceptibility of $\chi_\infty \approx 0.478$.

Furthermore, according to Eq.~(\ref{eq: chim fss scaling_nn ising}), the rescaled susceptibility $N[\chi_\infty(h_c) - \chi_m(N, h_z)]$ should collapse onto a single curve $\bar{\mathcal{G}}(X) = \mathcal{G}(X) - X \frac{\mathrm{d}\chi_\infty(h_z)}{\mathrm{d}h_z}|_{h_z=h_c}$ when plotted against the scaled driving field $X = N(h_z - h_c)$. As shown in Fig.~\ref{fig: fss nn ising}(h), the numerical data for various system sizes collapse well onto a single curve. This verifies the scaling functional form in Eq.~(\ref{eq: chim fss scaling_nn ising}).

\subsection{Nonequilibrium Dynamics and Finite-Time Scaling}

\begin{figure}
    \centering
    \includegraphics[width=1.0\linewidth]{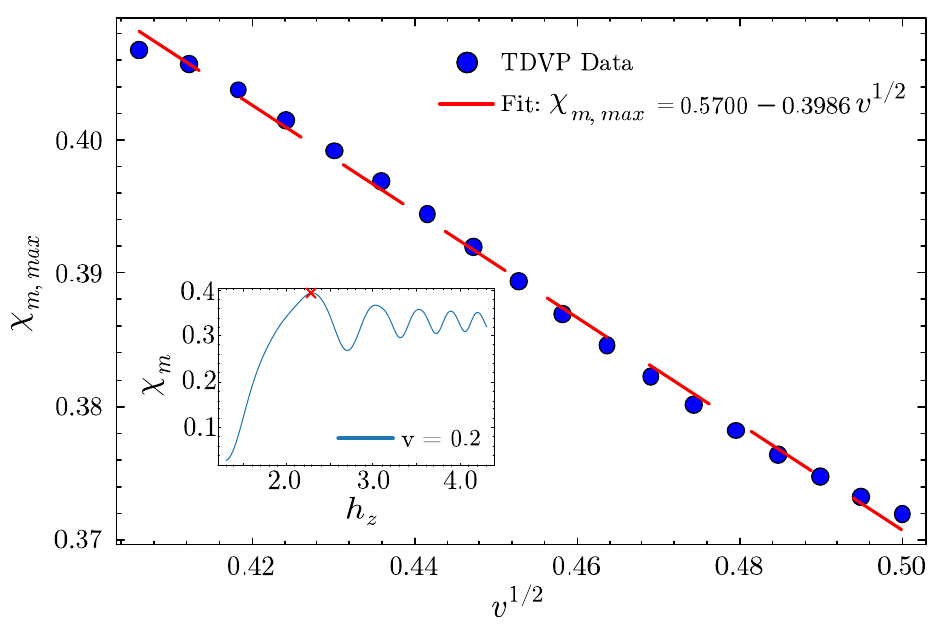}
    \caption{Nonequilibrium dynamical scaling of the ferromagnetic susceptibility. The real-time evolution of the one-dimensional tilted quantum Ising model ($N=259$, $J=1$, $h_x=0.125$, OBC) is simulated using the TDVP method. The system is linearly driven across the quantum spinodal point with various velocities $v$. Inset: A representative time-evolution trajectory of the ferromagnetic susceptibility $\chi_m$ (shown for $v=0.2$). The maximum value $\chi_{m,\max}$ is marked with a red cross at the first peak. Main panel: The extracted peaks $\chi_{m,\max}$ plotted against $v^{1/2}$. The numerical data exhibit a linear relationship (red dashed line), supporting the FTS prediction derived using adiabatic elimination.}
    \label{fig: fts nn ising}
\end{figure}

We now turn to the nonequilibrium dynamical consequences when the system is continuously driven across the quantum spinodal point. We note that the nonequilibrium dynamics and the standard FTS of the genuine critical staggered mode have been extensively investigated and confirmed in previous work~\cite{zhang2026arxiv}. Building upon those foundational results, our field-theoretic formulation now enables us to decode the elusive dynamical scaling behaviors of the ferromagnetic magnetization.

According to the FTS~\cite{zhang2026arxiv, gong2010NJP, Zhong2011book} or the Kibble-Zurek mechanism~\cite{Kibble1976jpa, Zurek1985nature, Dziarmaga2010AP}, when the system is subjected to a linear driving protocol $h_z(t) = h_z (0) + vt$ with a velocity $v$, the critical slowing down forces the system to fall out of equilibrium near the critical point. Consequently, the correlation length is dynamically frozen at a macroscopic scale determined by the driving velocity, $\xi \sim v^{-\nu/(1+z\nu)}$. For the (1+1)D Ising universality class ($z=1, \nu=1$), this dynamical freeze-out yields an effective infrared cutoff $\xi \sim v^{-1/2}$.

We now analytically deduce the dynamical scaling of the ferromagnetic order by substituting this dynamically frozen correlation length into the spatial integral relation derived in Eq.~(\ref{eq: correlation_integral}). By replacing the static infrared cutoff with the dynamic one ($\xi \sim v^{-1/2}$), we predict that the first dynamical peak of the ferromagnetic susceptibility is expected to scale as:
\begin{equation} \label{eq: fts_chim}
    \chi_{m,\max} \sim \chi_\infty - c v^{1/2},
\end{equation}
where $c$ is a positive, non-universal constant.

To numerically verify this dynamical prediction, we simulate the real-time evolution of a large-scale system ($N=259$, $J=1$, $h_x=0.125$ with open boundary conditions (OBC)) utilizing the time-dependent variational principle (TDVP) method~\cite{fishman2022, ITensorBase}. The system is initially prepared in the polarized all-down ferromagnetic metastable state. We then linearly sweep the longitudinal field $h_z$ across the spinodal region. As illustrated in the inset of Fig.~\ref{fig: fts nn ising}, the ferromagnetic susceptibility exhibits a prominent response during the dynamical transition. We systematically extract the maximum value of the ferromagnetic susceptibility $\chi_{m,\max}$ at its first peak for various driving velocities.

The main panel of Fig.~\ref{fig: fts nn ising} plots the extracted $\chi_{m,\max}$ against $v^{1/2}$. The TDVP numerical data exhibit a linear dependence, supporting the theoretical prediction of Eq.~(\ref{eq: fts_chim}). This agreement supports the use of adiabatic elimination within our field-theoretic framework to describe the scaling behavior in both static and nonequilibrium driven settings.

We also consider the NNN model and the BC model (see Appendix~\ref{app: more examples}). From the two examples, we further validate our theory.

\section{Summary and Discussion 
\label{sec: discussion}}

In this work, we establish a generalized, macroscopic field-theoretic framework to decode the emergent criticality deeply embedded within the metastable branches of FOQPTs. Moving beyond purely microscopic lattice models, our approach translates dynamical constraints arising from the vanishing of the $(\Delta, R)$-metastability at the quantum spinodal point into effective penalty interactions $H_\mathrm{constraint}$. By combining these penalties with the continuum limits of local entropies, we successfully construct effective Ginzburg-Landau functionals that capture the features of the constrained Hilbert subspaces. By applying adiabatic elimination, we analytically demonstrated that the ferromagnetic magnetization is not the primary driver of the emergent critical transition. Instead, it acts as a massive, non-critical background that is dynamically slaved to the genuine staggered critical fluctuations. This mechanism dictates the unconventional FSS behaviors of the ferromagnetic susceptibility, predicting a $1/N$ correction for the (1+1)D Ising universality and an $N^{-3/5}$ correction for the 3-state Potts universality (see Appendix~\ref{app: more examples}). The FTS collapses during linearly driven processes are also captured.

Crucially, the analytical superiority of this field-theoretic approach lies in its versatility across diverse and complex physical systems, as shown in Appendix~\ref{app: more examples}. In the one-dimensional NNN quantum Ising model, our framework derives the emergence of a chiral Lifshitz invariant and a cubic anisotropy term, naturally placing the system within the chiral clock model. Furthermore, by extending the theory to the spin-1 BC model, we uncovered a mechanism induced by the entropic energy, allowing $\phi_m$ and $\phi_q$ to evolve synchronously. This mechanism proves that within the superheated spinodal regime, as the spin-1 BC model with a $\phi^6$ nature is subject to dynamical constraints, it smoothly collapses back into a simple scalar $\phi^4$ theory. Ultimately, our work bridges a critical theoretical gap between microscopic Hilbert space restrictions and macroscopic continuous field theories. This generalized framework provides a comprehensive and universal lens through which to explore the intricate interplay between metastability, dynamical blockades, and emergent quantum criticality in quantum many-body systems.

Looking forward, this framework opens several promising avenues for future research. While our current numerical verifications are done on one-dimensional models, the macroscopic continuous formulation can be straightforwardly extended to high-dimensional systems. This extension could reveal richer constrained phase diagrams, potentially hosting novel universality classes and topological defects~\cite{humar2026arxiv}. Additionally, the predicted response of the non-critical macroscopic background variables can be tested experimentally. Modern quantum simulators, such as programmable Rydberg atom arrays where the nonequilibrium dynamics are naturally and precisely realized, provide possible experimental platforms for our theoretical predictions~\cite{bernien2017Nature}.

\begin{acknowledgments}
Chiao Wang and H. T. Quan acknowledge the support from the National Natural Science Foundation of China under grants 12375028 and 12521004.
\end{acknowledgments}

\appendix

\section{\label{app: quantum metastbility}
Microscopic Mechanism of Emergent Criticality around Quantum Spinodal Points}

This appendix briefly reviews the microscopic theory of FOQPT dynamics based on the concept of $(\Delta, R)$-metastability~\cite{yin2025PRX}. We first outline the general theoretical framework and subsequently apply it to the one-dimensional tilted quantum Ising model.

In standard symmetry-breaking phase transitions, the definition of metastability using coarse-grained free energy landscapes becomes ambiguous in realistic short-range quantum systems due to the lack of a rigorously defined local order parameter field. To overcome this, recent studies have introduced the notion of $(\Delta, R)$-metastability.

Consider a local Hamiltonian $H(\lambda)$ describing a system driven across a FOQPT by a time-dependent parameter $\lambda$. The interaction range of $H(\lambda)$ is denoted by $\rho$, defined as the maximum spatial support of any single interaction term in the Hamiltonian. For a local Hermitian operator $\mathcal{O}$ with a spatial support diameter $l \le R$, a state $|\psi\rangle$ is defined as $(\Delta, R)$-metastable with respect to $H(\lambda)$ if the perturbed state raises the mean energy by at least $\Delta$:
\begin{equation}
    \langle H(\lambda)\rangle_{(\mathcal{O}-\langle\mathcal{O}\rangle_{\ket{\psi}})|\psi\rangle} - \langle H(\lambda)\rangle_{|\psi\rangle} \ge \Delta,
\end{equation}
where $\langle\mathcal{O}\rangle_{\ket{\psi}} \equiv \langle\psi|\mathcal{O}|\psi\rangle/\langle\psi|\psi\rangle$.

The quantum spinodal point $\lambda^{\text{sp}}$ is subsequently defined as the parameter threshold at which the system completely loses this metastability for a certain $R$. At this point, the energy barrier vanishes ($\Delta = 0$), meaning there exists a specific local operator $\mathcal{O}_j$ centered at site $j$ such that the local excitation costs strictly zero energy:
\begin{equation}
    \langle H(\lambda^{\text{sp}})\rangle_{(\mathcal{O}_j-\langle\mathcal{O}_j\rangle_{\ket{\psi}})|\psi\rangle} - \langle H(\lambda^{\text{sp}})\rangle_{|\psi\rangle} = 0.
\end{equation}

By translating the operator $\mathcal{O}_j$ across the lattice, a macroscopic number of zero-energy local excitations can be generated. However, because the original Hamiltonian possesses a finite interaction range $\rho$, these excitations only remain energetically degenerate with the metastable background $|\psi\rangle$ provided that no two distinct excitations are coupled by the Hamiltonian. This imposes a spatial condition: any two operators $\mathcal{O}_j$ and $\mathcal{O}_k$ must be separated by a distance of at least $\rho+1$. Configurations with closer-spaced excitations incur a finite energy penalty and are gapped out from the degenerate manifold.

This energetic gap dynamically decouples a restricted, dynamically constrained Hilbert subspace, analogous to the Rydberg blockade mechanism. This blockade structure inherently imposes an emergent discrete translational symmetry, denoted as $\mathbb{Z}_n$, with periodicity $n = \rho + R$.

To concretely demonstrate how this general theory dictates the constrained dynamics, we apply it to the one-dimensional tilted quantum Ising model discussed in the main text. Setting the ferromagnetic coupling $J=1$ and the transverse field $h_x \ll 1$, the Hamiltonian reads:
\begin{equation}
    H = -\sum_j \sigma_j^z \sigma_{j+1}^z - h_z \sum_j \sigma_j^z - h_x \sum_j \sigma_j^x.
\end{equation}
Here, the interaction range is $\rho=1$ (nearest-neighbor coupling). The system is prepared in the fully polarized all-down ground state $|\psi_0\rangle = |\downarrow\downarrow\cdots\downarrow\rangle$, which becomes a metastable state when $h_z$ crosses zero to positive values.

To determine the quantum spinodal point, we consider the local single-spin-flip operator $\mathcal{O}_j = \sigma_j^x$, which gives $R=1$. Evaluating the energy change induced by a single flip yields:
\begin{equation}
    \langle H(h_z)\rangle_{\sigma_j^x|\psi_0\rangle} - \langle H(h_z)\rangle_{|\psi_0\rangle} = 4 - 2h_z.
\end{equation}
Setting this energy cost to zero strictly identifies the quantum spinodal point at $h_z^\text{sp} = 2$.

At $h_z^{\text{sp}} = 2$, single isolated spin flips cost zero energy. However, applying two adjacent flip operators $\sigma_j^x \sigma_{j+1}^x$ breaks the zero-energy resonance due to the $\sigma_j^z \sigma_{j+1}^z$ interaction. According to the general theory, since $\rho=1$ and $R=1$, the dynamically allowed configurations must satisfy a separation distance of at least $\rho+R = 2$. This confirms the blockade rule: no two adjacent spins can be flipped simultaneously.

The emergent discrete translational symmetry of this constrained subspace is given by $n = \rho + R = 2$, indicating a spontaneous $\mathbb{Z}_2$ symmetry breaking. By projecting the original Hamiltonian onto this isolated zero-energy manifold utilizing the Schrieffer-Wolff transformation~\cite{bravyi2011AoP}, the effective Hamiltonian governing the dynamics up to the leading order of $h_x$ is derived as the PXP model:
\begin{equation}
    H_\text{PXP} = -(h_z - h_z^\text{sp})\sum_j \sigma_j^z - h_x \sum_j P_{j-1}^\downarrow \sigma_j^x P_{j+1}^\downarrow,
\end{equation}
where $P^\downarrow = (1-\sigma^z)/2$ is the projector enforcing the non-adjacent constraint.

This microscopic derivation justifies our approach in the main text, where we translate this exact projection $P^\downarrow$ into a macroscopic field-theoretic framework by introducing the penalty interaction $H_\text{constraint} \propto U$~\cite{bernien2017Nature, turner2018NP, yao2022PRB}.

\section{\label{app: coarse-graining}
Relation Between the Local Entropy and the Hubbard-Stratonovich Transformation}

In the main text, we construct the continuous field theory by relaxing the discrete spin variables and introducing a phenomenological entropic energy, $V_{\mathrm{loc}} = k_B T\sum_\alpha p_\alpha\ln p_\alpha = -T S_{\mathrm{loc}}$. In this appendix, we describe the relation between this approach and the H-S transformation at the single-site level. By analyzing the local Boltzmann distribution, we show that the local information entropy and the H-S single-site generating functional are connected via Legendre duality.

In the standard H-S transformation, interacting spins are decoupled by introducing an auxiliary continuous field $h$ (representing the fluctuating molecular field). For a single Ising spin $S \in \{-1, 1\}$, the local partition function in the presence of this auxiliary field is:
\begin{equation}
    Z_0(h) = \text{Tr} \, e^{h S} = e^h + e^{-h} = 2\cosh(h).
\end{equation}
The logarithm of this partition function, $W(h) = \ln Z_0(h)$, serves as the exact generating function for the local moments.

Under this auxiliary field, the local spin states obey the Boltzmann distribution. The probabilities of the spin being up ($p_+$) and down ($p_-$) are given by:
\begin{equation}
    p_+ = \frac{e^h}{Z_0}, \quad p_- = \frac{e^{-h}}{Z_0}.
\end{equation}
The local continuous magnetization $m$ is defined as the expectation value of the spin. Utilizing the normalization condition $p_+ + p_- = 1$, we have:
\begin{equation}
    m = \langle S \rangle = (+1)p_+ + (-1)p_- = p_+ - p_-.
\end{equation}

Now, let us evaluate the local information entropy using $\frac{V_{\mathrm{loc}}}{k_B T}(m) \equiv v_{\mathrm{loc}}(m) = p_+ \ln p_+ + p_- \ln p_-$, where $v_{\mathrm{loc}}(m)$ is $V_{\mathrm{loc}}(m)$ in energy units of $k_B T$. Substituting the explicit Boltzmann probabilities into this expression yields:
\begin{equation}
\begin{aligned}
    v_{\mathrm{loc}}(m) &= p_+ \ln\left(\frac{e^h}{Z_0}\right) + p_- \ln\left(\frac{e^{-h}}{Z_0}\right) \\
           &= p_+ (h - \ln Z_0) + p_- (-h - \ln Z_0) \\
           &= h(p_+ - p_-) - (p_+ + p_-)\ln Z_0.
\end{aligned}
\end{equation}
Recognizing that $p_+ - p_- = m$ and $p_+ + p_- = 1$, the equation simplifies exactly to:
\begin{equation}
    v_{\mathrm{loc}}(m) = h m - \ln Z_0(h).
\end{equation}
Rearranging this relation gives the fundamental equation:
\begin{equation}
    \ln Z_0(h) = h m - v_{\mathrm{loc}}(m).
\end{equation}

This relation is precisely the definition of a Legendre transformation. It shows that the phenomenological entropic energy $V_{\mathrm{loc}}(m)$ (a function of the physical order parameter $m$) and the exact H-S generating functional $\ln Z_0(h)$ (a function of the auxiliary field $h$) are exact Legendre duals of each other.

Therefore, while constructing the effective continuous potential by directly substituting discrete spins with the continuous field $m$ and adding the $p \ln p$ term is not strictly equivalent to performing a full H-S transformation, they are profoundly connected through this Legendre duality at the single-site level. Expanding $V_{\mathrm{loc}}$ in powers of $m$ naturally generates the identical $m^2$ mass term and $m^4$ nonlinear restoring forces characteristic of the exact Ginzburg-Landau theory. This guarantees that our physical approach faithfully reproduces the precise algebraic structure, the fundamental symmetries, and the topological landscape of the exact formulation, thereby providing a robust mathematical foundation for the field-theoretic framework utilized in the main text.

\section{\label{app: rigorous coarse-graining}
Coarse-Graining via Exact Imaginary-Time Chain and Spatial Mean-Field Approximation}

In the main text, the continuous field theory is introduced by a derivation using a single-site Bragg-Williams approximation on the spatiotemporal lattice, which encounters a pathological divergence in the continuous-time limit ($\epsilon \to 0$). Specifically, the imaginary-time coupling $K_\tau = -\frac{1}{2}\ln\tanh(\epsilon h_x)$ diverges to infinity, implying extremely strong correlations between adjacent time slices ($\langle S_{j,n} S_{j,n+1} \rangle \to 1$). A single-site factorization artificially breaks this strong correlation, resulting in inaccurate coefficients and behaviors of the free-energy functional.

To derive the effective Ginzburg-Landau functional more accurately and avoid this artificial divergence, we can introduce a hierarchical coarse-graining scheme: we first treat the continuous imaginary-time chain exactly, and then apply a mean-field approximation only along the spatial direction.

We start by considering an isolated time chain with a transverse field $h_x$, subjected to a dimensionless uniform source $\eta$. The transfer matrix for this classical one-dimensional chain is given by:
\begin{equation}
    T_{ss'} = \exp\left[K_\tau s s' + \frac{\eta}{2}(s + s')\right],
\end{equation}
where $s, s' \in \{+1, -1\}$. The maximum eigenvalue of this transfer matrix can be exactly solved as:
\begin{equation}
    \lambda_+(\eta) = e^{K_\tau} \left[ \cosh\eta + \sqrt{\sinh^2\eta + e^{-4K_\tau}} \right].
\end{equation}
To take the continuous-time limit ($\epsilon \to 0$), we introduce a physical source $\ell$ such that $\eta = \epsilon \ell$. Recalling the relation $e^{-2K_\tau} = \tanh(\epsilon h_x) \approx \epsilon h_x$, the generating function per unit physical time in the limit of zero temperature evaluates to:
\begin{equation}
    w_0(\ell) = \lim_{\epsilon \to 0} \frac{\ln \lambda_+(\epsilon \ell) - \ln \lambda_+(0)}{\epsilon} = \sqrt{h_x^2 + \ell^2} - h_x.
\end{equation}
The exact Legendre potential $v_0(q)$, which represents the local free energy cost for a fixed magnetization $q$, is obtained via the Legendre transformation $v_0(q) = \sup_\ell \{ \ell q - w_0(\ell) \}$. Evaluating this supremum yields a radical function (omitting the additive constant):
\begin{equation}
    v_0(q) = -h_x \sqrt{1-q^2}, \quad |q| \le 1.
\end{equation}
Crucially, the curvature of this local potential at $q=0$ is $v_0''(0) = h_x$, which is finite and strictly positive. This cures the $1 - 2K_\tau \to -\infty$ divergence encountered in the single-site Bragg-Williams approximation.

Next, we introduce the spatial mean-field coupling between adjacent chains. To clearly illustrate the method, we apply this scheme to the unconstrained Hamiltonian of the one-dimensional tilted Ising model [Eq.~(\ref{eq: H0_NNising_cl})] as an example. To capture the two-sublattice structure, we define the magnetizations on the two sublattices as $q_A = m + \phi$ and $q_B = m - \phi$. Substituting these into the chain potential and incorporating the spatial interactions, the static spatial mean-field free energy density $f_{\text{chainMF}}$ becomes:
\begin{equation}
\begin{aligned}
    f_{\text{chainMF}}(m, \phi) = &\frac{v_0(m+\phi) + v_0(m-\phi)}{2} \\
    &- J(m^2 - \phi^2) - h_z m + \text{const.},
\end{aligned}
\end{equation}
for $S_\text{eff}=\int d\tau\sum_j f_j$.

By Taylor expanding the radical potential $v_0(q)$ for small fields $m$ and $\phi$, we obtain:
\begin{equation}
\begin{aligned}
    f_{\text{chainMF}}(m, \phi) = &\text{const.} - h_z m + \frac{h_x - 2J}{2}m^2 + \frac{h_x + 2J}{2}\phi^2 \\
    &+ \frac{h_x}{8} \left( m^4 + 6m^2\phi^2 + \phi^4 \right) + O(q^6).
\end{aligned}
\end{equation}
This expansion naturally reproduces the exact algebraic structure used in the main text. We can directly identify the effective bare mass parameters $r_m = h_x - 2J$ and $r_\phi = h_x + 2J$. Because $J > 0$, the staggered mass $r_\phi$ is larger than the ferromagnetic mass $r_m$, confirming that the staggered mode is heavily penalized and suppressed in the unconstrained thermodynamic regime. Furthermore, the expansion explicitly yields the indispensable positive cross-coupling term $\sim m^2 \phi^2$, which demonstrates that such interactions governing the adiabatic elimination are fundamental physical features.

Finally, the temporal kinetic (gradient) terms can be derived from the non-local temporal correlations of the exact continuous-time chain. The exact connected correlation function of the unperturbed chain at zero temperature is $C_0(\tau) = e^{-2h_x|\tau|}$, which yields a response kernel in the Matsubara frequency space as:
\begin{equation}
    \chi_0(i\omega) = \frac{4h_x}{\omega^2 + 4h_x^2}.
\end{equation}
The quadratic part of the exact temporal effective action $\Gamma_0^{(2)}[q]$ is determined by the inverse susceptibility:
\begin{equation}
\begin{aligned}
    \Gamma_0^{(2)}[q] &= \frac{1}{2} \int \frac{d\omega}{2\pi} \chi_0^{-1}(i\omega) |q_\omega|^2 \\
    &= \frac{1}{2} \int \frac{d\omega}{2\pi} \left( h_x + \frac{\omega^2}{4h_x} \right) |q_\omega|^2.
\end{aligned}
\end{equation}
Transforming back to the imaginary-time domain, the $\omega^2$ term translates to the temporal gradient $-(\partial_\tau)^2$. This gives the temporal action per chain as $\int d\tau \left[ \frac{h_x}{2}q^2 + \frac{1}{8h_x}(\partial_\tau q)^2 \right]$. When substituting the two-sublattice fields $q_{A,B} = m \pm \phi$ and averaging over the unit cell, the kinetic term naturally decouples into the ferromagnetic and staggered components. This yields the correct, finite temporal kinetic free energy density:
\begin{equation}
    f_{\text{kin, } \tau} = \frac{1}{8h_x} (\partial_\tau m)^2 + \frac{1}{8h_x} (\partial_\tau \phi)^2.
\end{equation}

Combining the exact imaginary-time chain integration with the spatial mean-field approximation provides a robust, divergence-free mathematical foundation for the effective field theory.

\section{Illustration with Two Other Examples
\label{app: more examples}}

To demonstrate that the proposed field-theoretic framework is a general feature rather than a model-specific artifact, we now apply our formalism to two distinct quantum systems: the one-dimensional NNN quantum Ising model, and the one-dimensional quantum BC model. In both cases, we will illustrate how macroscopic, non-critical backgrounds universally adapt to emergent critical fluctuations regardless of the underlying microscopic details.

\subsection{Next-Nearest-Neighbor Ising Model
\label{sec: NNN ISing}}

To explore the applicability of our macroscopic field-theoretic framework, we now extend it to the one-dimensional NNN quantum Ising model. The Hamiltonian reads:
\begin{equation}
\begin{aligned}
    H_0 = & -J_1 \sum_j \sigma_j^z \sigma_{j+1}^z - J_2 \sum_j \sigma_j^z \sigma_{j+2}^z \\
    &- h_z \sum_j \sigma_j^z - h_x \sum_j \sigma_j^x.
\end{aligned}
\end{equation}

We assume the system is initially prepared in the polarized all-down ferromagnetic state at $h_z<0$, and is driven across the FOQPT process by increasing $h_z$. The quantum spinodal point is at $h_z^{\text{sp}} = 2(J_1 + J_2)$. At this critical threshold, generating an isolated local excitation costs zero energy. However, due to the $J_1$ and $J_2$ interactions, creating multiple excitations in close proximity, specifically nearest or NNN excitations, incurs finite energy penalties. These finite energy gaps dynamically decouple a restricted Hilbert subspace, imposing dynamical constraints that block closely packed excitations. The maximum allowed excitation density in this constrained manifold is $1/3$, which naturally breaks the original translational symmetry to an emergent $\mathbb{Z}_3$ discrete translational symmetry. This constraint can be effectively described by
\begin{equation}
\begin{aligned}
    H_\text{constraint} = &\frac{U_1}{4}\sum_j (1+\sigma^z_j)(1+\sigma^z_{j+1}) \\
    &+ \frac{U_2}{4}\sum_j (1+\sigma^z_j)(1+\sigma^z_{j+2}).
\end{aligned}
\end{equation}
where $U_1$ and $U_2$ parameterize the energy gaps for the nearest and next-nearest neighbor configurations.

Following a similar approach to Sec.~\ref{sec: framework and NN Ising}, by mapping the quantum system to its classical counterpart, the Hamiltonian can be written as
\begin{align}
    &\begin{aligned}
        H_0 = &- \epsilon J_1 \sum_{\braket{ij}_x} S_i S_{j}- \epsilon J_2 \sum_{\braket{\braket{ij}}_x} S_i S_{j} \\
        &- K_\tau \sum_{\braket{ij}_\tau} S_i S_{j} - \epsilon h_z \sum_j S_j,
    \end{aligned} \\
    &\begin{aligned}
        H_\text{constraint} = &\frac{\epsilon U_1}{4}\sum_{\braket{ij}_x} (1+S_i)(1+S_{j}) \\
        &+ \frac{\epsilon U_2}{4}\sum_{\braket{\braket{ij}}_x} (1+S_i)(1+S_{j}),
    \end{aligned}
\end{align}
where $\braket{ij}$ and $\braket{\braket{ij}}$ refer to the nearest and next-nearest neighbors. These interactions occur either in the real space direction (subscript $x$) or the imaginary time direction (subscript $\tau$). Here, $\epsilon$ is the size of the time slice for the quantum-to-classical mapping, and $K_\tau = -\frac{1}{2} \ln \tanh(\epsilon h_x)$.

To capture the spatial mode associated with the emergent $\mathbb{Z}_3$ symmetry driven by the constraints, we introduce a spatially varying order parameter decomposition. The local continuous spin field $S_j$ at site $x_j$ is decomposed into a ferromagnetic magnetization component $m(x_j)$ and a complex order parameter $\phi(x_j)$ representing the density wave with a wavevector $Q = (2\pi/3, 0)$, which has a value of $2\pi/3$ in the real space direction:
\begin{equation}
    S_j \approx m(x_j) + \phi(x_j) e^{i Q \cdot x_j} + \phi^*(x_j) e^{-i Q \cdot x_j}.
    \label{eq:decomposition_nnn}
\end{equation}

The entropic energy is expanded up to the fourth order, as done in the main text,
\begin{equation}
    V_{\mathrm{loc}} = \frac{a_0}{2}S_j^2 + \frac{b_0}{4}S_j^4.
\end{equation}

A crucial feature of this $\mathbb{Z}_3$ decomposition emerges when evaluating the spatial gradient terms induced by the lattice interactions. When taking the continuum limit via a Taylor expansion $\phi(x_j \pm a) \approx \phi \pm a\partial_x \phi + \frac{a^2}{2}\partial_x^2 \phi$, the associated phase factors shift as $e^{i 2\pi (x_j \pm a)/3} = e^{i 2\pi x_j / 3} e^{\pm i 2\pi/3}$. Because $e^{\pm i 2\pi/3} = -1/2 \pm i\sqrt{3}/2$, the first-order spatial derivatives from the forward and backward neighbors do not completely cancel out as they do in the standard $\mathbb{Z}_2$ staggered case ($e^{\pm i\pi} = -1$). Instead, the cross terms between the complex field and its spatial derivative generate a chiral gradient term (or Lifshitz invariant) of the form $i\alpha (\phi \partial_x \phi^* - \phi^* \partial_x \phi)$, where $\alpha$ is a constant determined by the couplings $J_1$ and $J_2$.

Substituting Eq.~(\ref{eq:decomposition_nnn}) into the unconstrained Hamiltonian and combining it with the entropic energy, we integrate out the spatial oscillations to obtain the unconstrained free energy density $f_0(m, \phi)$:
\begin{equation}
\begin{aligned}
    f_0(m, \phi) = &\frac{r_m}{2}m^2 + \frac{u}{4}m^4 + \frac{r_\phi}{2} |\phi|^2 + \frac{6u}{4}|\phi|^4 \\
    &+ u m\big(\phi^3 + (\phi^*)^3\big) + 3u m^2 |\phi|^2 - h_z m,
\end{aligned}
\end{equation}
along with the spatial gradient and chiral terms. Here, the masses are given by $r_m \propto a_0 - 2K_\tau - 2 \epsilon (J_1+J_2)$ and $r_\phi \propto 2a_0 - 4K_\tau + 2\epsilon(J_1+J_2)$. Thus, the staggered mass is significantly positive ($r_\phi \gg r_m$), heavily penalizing and suppressing the complex staggered mode $\phi$ in the unconstrained thermodynamic regime.

However, incorporating the dynamical constraint $H_\text{constraint}$ fundamentally reshapes this energy landscape. The macroscopic penalties effectively translate into parameter shifts: $\epsilon\tilde{h}_z = \epsilon h_z - \epsilon\frac{U_1+U_2}{2}$, $\tilde{r}_m = r_m + \epsilon\frac{U_1+U_2}{2}$, and a negative mass correction for the critical mode, $\tilde{r}_\phi = r_\phi -\epsilon\frac{U_1+U_2}{2}$. Absorbing these corrections, the complete constrained free energy density is formulated as:
\begin{equation}
\begin{aligned}
    &f(m,\phi) = \left( \frac{\tilde{r}_m}{2}m^2 + \frac{u}{4}m^4 - \tilde{h}_z m \right) \\
    &+ c_{mx}(\nabla m)^2 +c_{m\tau} (\partial_\tau m)^2 \\
    &+ c_{\phi x}|\nabla \phi|^2 +c_{\phi\tau} |\partial_\tau \phi|^2 + i\alpha ( \phi \partial_x \phi^* - \phi^* \partial_x \phi) \\
    &+ \frac{\tilde{r}_\phi}{2} |\phi|^2 + \frac{3u}{2}|\phi|^4 + 3u m^2 |\phi|^2 + u m \big( \phi^3 + (\phi^*)^3 \big).
\end{aligned}
\end{equation}

Finally, we use adiabatic elimination to remove the massive ferromagnetic background by imposing $\partial f / \partial m = 0$. Neglecting the spatial gradient of $m$, the extremum condition yields:
\begin{equation}
    \tilde{r}_m m + u m^3 - \tilde{h}_z + 6u m |\phi|^2 + u \big( \phi^3 + (\phi^*)^3 \big) = 0.
\end{equation}
As the system approaches the emergent critical point, the complex order parameter $\phi$ is small. We can perform a perturbative expansion $m(x) = m_0 + \delta m(x)$, where $m_0$ represents the ferromagnetic background determined by the unperturbed state equation
\begin{equation}
    \tilde{r}_m m_0 + u m_0^3 = \tilde{h}_z.
\end{equation}
Retaining terms up to the leading orders in $\phi$, the response of the ferromagnetic magnetization is derived as:
\begin{equation}
    \delta m \approx - \frac{6u m_0 |\phi|^2 + u\big(\phi^3 + (\phi^*)^3\big)}{\tilde{r}_m + 3u m_0^2}.
\end{equation}
This response relation indicates that the ferromagnetic background dynamically responds to the staggered mode.

By substituting this relation back into the free energy density to eliminate $m$, we arrive at a purely $\phi$-dependent effective field theory:
\begin{equation}
\begin{aligned}
    f_\text{eff}(\phi) &= c_{\phi x}|\nabla \phi|^2 +c_{\phi\tau} |\partial_\tau \phi|^2 + i\alpha ( \phi \partial_x \phi^* - \phi^* \partial_x \phi) \\
    &+ \frac{1}{2} r_{\phi, \text{eff}} |\phi|^2 + w_\text{eff} \big( \phi^3 + (\phi^*)^3 \big) + \frac{1}{4} u_{\phi, \text{eff}} |\phi|^4,
\end{aligned}
\end{equation}
where $r_{\phi, \text{eff}} = \tilde{r}_\phi + 6u m_0^2$ is the renormalized effective mass, and $w_\text{eff} = u m_0$ serves as the effective cubic anisotropy coupling.

This macroscopic derivation demonstrates that the effective criticality embedded within the dynamically constrained $\mathbb{Z}_3$ subspace is governed by a complex scalar field theory. The simultaneous presence of the cubic anisotropy term [$\sim (\phi^3 + (\phi^*)^3)$] and the chiral Lifshitz invariant places the spinodal continuous transition within the chiral clock model.

\begin{figure}
    \centering
    \includegraphics[width=1.0\linewidth]{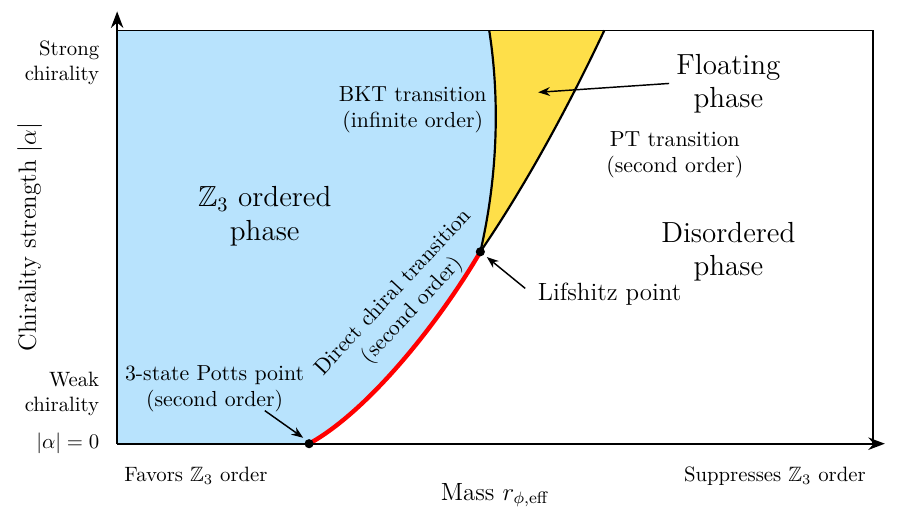}
    \caption{Schematic phase diagram of the effective chiral scalar field theory for the NNN Ising model. The landscape features three distinct macroscopic phases: a symmetric disordered phase, a commensurate $\mathbb{Z}_3$ ordered phase, and an IC floating phase. For weak chirality below the Lifshitz point, the system undergoes a direct continuous phase transition. For strong chirality, the IC floating phase emerges, bounded by a Pokrovsky-Talapov commensurate-incommensurate transition (2nd non-CFT PT) and a Berezinskii-Kosterlitz-Thouless (BKT) transition.}
    \label{fig: chiral_clock_model}
\end{figure}

The phase diagram of such a chiral functional is well established in classic statistical mechanics~\cite{huse1981prb, ostlund1981prb, whitsitt2018prb, nyckees2021NuclearPhyB}. As shown in Fig.~\ref{fig: chiral_clock_model}, it famously hosts three distinct phases driven by the interplay between the mass term $r_{\phi, \text{eff}}$ and the chiral parameter $\alpha$: a disordered phase, a $\mathbb{Z}_3$ symmetry-broken commensurate ordered phase, and an incommensurate (IC) floating phase characterized by long-wavelength spatial modulations. Without the chiral coupling $\alpha$, the system undergoes a direct continuous phase transition from the disordered to the commensurate phase, governed exactly by the standard 3-state Potts universality class.

While our field theory captures this rich macroscopic landscape, verifying these intricate critical behaviors numerically is highly non-trivial. As is well known in one-dimensional constrained models, transitions involving $\mathbb{Z}_3$ chiral symmetry breaking are susceptible to substantial finite-size effects. In our ED simulations, the system sizes are strictly limited ($N \le 15$). Because these accessible sizes are significantly smaller than the characteristic wavelength of the IC spatial modulation ($\sim 1/\alpha$), the floating IC phase is artificially suppressed by the boundary conditions. Consequently, the extracted FSS behavior suffers from severe crossover effects, appearing to degenerate inevitably into an effective standard 3-state Potts universality class.

\begin{figure*}
    \centering
    \includegraphics[width=1.0\linewidth]{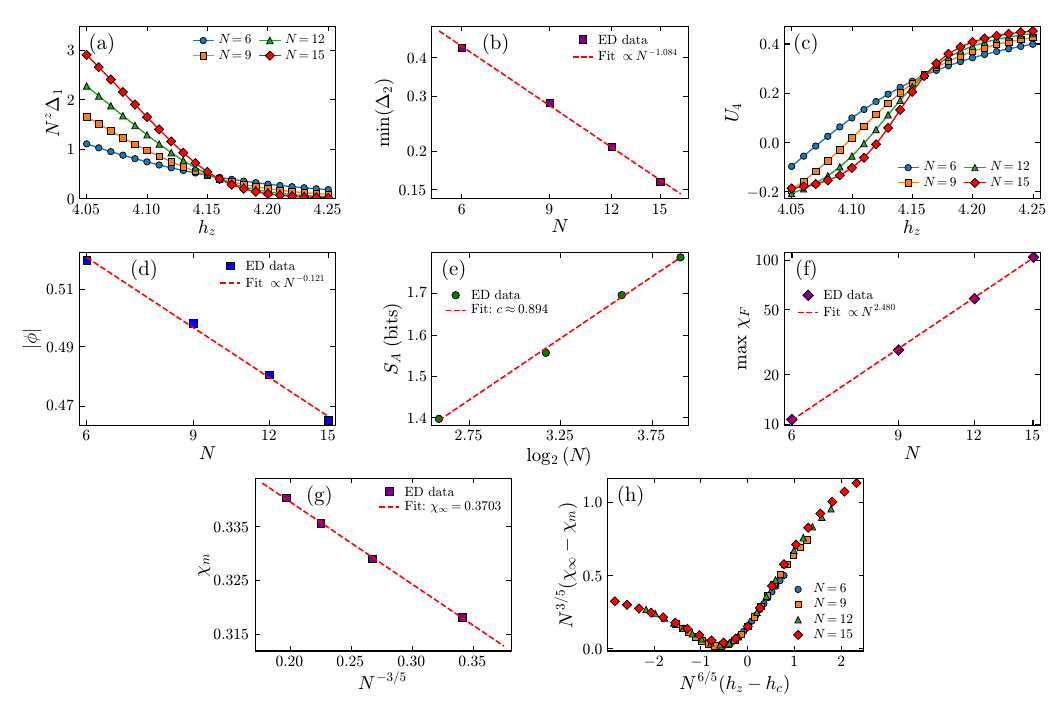}
    \caption{Static finite-size scaling verification in the NNN quantum Ising model with $h_x = 0.2$, $J_1=1$ and $J_2=1$, PBC. Data are obtained via ED within the dynamically constrained $\mathbb{Z}_3$ subspace for sizes $N \in \{6, 9, 12, 15\}$.
    (a, c) Universal crossings of the scaled energy gap and the Binder cumulant pinpoint the emergent critical point at $h_z^c \approx 4.16$.
    (b, d, e, f) FSS extractions for the genuine critical modes. The extracted exponents ($z \approx 1.084$, $\beta/\nu \approx 0.121$, $c \approx 0.894$, and $2/\nu \approx 2.480$) are close to the values for the standard 3-state Potts universality class ($z=1, \beta/\nu \approx 0.133, c=0.8, 2/\nu=2.4$).
    (g, h) Verification of the magnetization scaling predicted by adiabatic elimination. (g) The ferromagnetic susceptibility follows a predicted fractional $N^{-3/5}$ linear scaling, which originates from the spatial integral of the thermal operator correlation ($\sim 1/x^{8/5}$) in the 3-state Potts CFT. (h) Data collapse of the rescaled susceptibility $N^{3/5}(\chi_\infty - \chi_m)$ plotted against the scaled longitudinal field $N^{6/5}(h_z - h_c)$, verifying the scaling functional form described in Eq.~(\ref{eq: chim fss scaling_nnn_ising}).}
    \label{fig: fss_nnn_ising}
\end{figure*}

To corroborate this theoretical picture, we conduct ED simulations on the NNN quantum Ising model across system sizes $N \in \{6, 9, 12, 15\}$ with $h_x = 0.2$, $J_1=1$, $J_2=1$, PBC. As anticipated, the stringent spatial restriction completely suppresses the long-wavelength IC modulations. Consequently, the effective critical behavior extracted from our small-scale FSS fits maps onto the commensurate 3-state Potts universality class.

As shown in Fig.~\ref{fig: fss_nnn_ising}(a) and (c), the emergent critical point is precisely pinpointed at $h_z^c \approx 4.16$ by the universal crossings of the scaled energy gap $N^z \Delta_1$ and the Binder cumulant $U_4$. At this critical threshold, the FSS fits for the minimum energy gap $\min(\Delta_2)$, the complex order parameter amplitude $|\phi|$, the half-chain entanglement entropy $S_A$, and the maximum fidelity susceptibility $\max \chi_F$ yield effective critical exponents of $z \approx 1.084$, $\beta/\nu \approx 0.121$, $c \approx 0.894$, and $2/\nu \approx 2.480$, respectively. Despite the expected finite-size corrections in small-scale $\mathbb{Z}_3$ models, these numerical extractions are in agreement with the 3-state Potts predictions ($z=1$, $\beta/\nu = 2/15 \approx 0.133$, $c = 4/5 = 0.8$, and $2/\nu = 12/5 = 2.4$)~\cite{wu1982RevOfModernPhy, belavin1984NuclearPhyB, dotsenko1984NuclearPhyB}. This numerical emergence of the 3-state Potts criticality supports our theoretical interpretation of the finite-size cutoff.

Having established the effective critical mode, we now turn to the response of the ferromagnetic magnetization to the critical mode. Our field theory predicts that the resulting scaling depends on the universality class. In the 3-state Potts CFT, the composite operator $|\phi|^2$, corresponding to the leading thermal operator $\epsilon(x)$, possesses a fractional scaling dimension $\Delta_\epsilon = 4/5$. Consequently, its two-point correlation function decays universally as $\langle \epsilon(x) \epsilon(0) \rangle_c \sim 1/x^{2\Delta_\epsilon} = 1/x^{8/5}$. By substituting this algebraic decay into the spatial integral relation, the ferromagnetic susceptibility is predicted to scale as:
\begin{equation} \label{eq: chim_scaling_nnn}
    \chi_m \propto \int_a^N \frac{1}{x^{8/5}} \text{d}x = \left[ -\frac{5}{3} x^{-3/5} \right]_a^N = \chi_\infty - c_0 N^{-3/5}.
\end{equation}
This yields a distinct prediction: the finite-size correction of the non-critical magnetization in the NNN model is expected to scale as $N^{-3/5}$, which differs from the $1/N$ correction observed in the (1+1)D Ising case in the main text. The standard FSS ansatz for the ferromagnetic susceptibility takes the form:
\begin{equation} \label{eq: chim fss scaling_nnn_ising}
    \chi_m(N, h_z) = \chi_\infty(h_z) - N^{-3/5} \mathcal{G}\left( (h_z - h_c)N^{6/5} \right),
\end{equation}
where $\mathcal{G}(x)$ is a universal scaling function, and we have used $\nu = 5/6$ for the 3-state Potts universality class.

Our numerical results support this scaling behavior. As depicted in Fig.~\ref{fig: fss_nnn_ising}(g), the ferromagnetic susceptibility $\chi_m$ at $h_z^c$ follows the $N^{-3/5}$ linear dependence, yielding an extrapolated bulk background $\chi_\infty(h_c) \approx 0.370$.

Furthermore, according to Eq.~(\ref{eq: chim fss scaling_nnn_ising}), plotting the rescaled susceptibility $N^{3/5}[\chi_\infty(h_c) - \chi_m(N, h_z)]$ against the scaled field $X = N^{6/5}(h_z - h_c)$ should result in a data collapse (the difference between $[\chi_\infty(h_z) - \chi_m(N, h_z)]$ and $[\chi_\infty(h_c) - \chi_m(N, h_z)]$ is higher-order). As shown in Fig.~\ref{fig: fss_nnn_ising}(h), the numerical data from different system sizes collapse well onto a single curve. This verifies the scaling functional form in Eq.~(\ref{eq: chim fss scaling_nnn_ising}).

\begin{figure}
    \centering
    \includegraphics[width=1.0\linewidth]{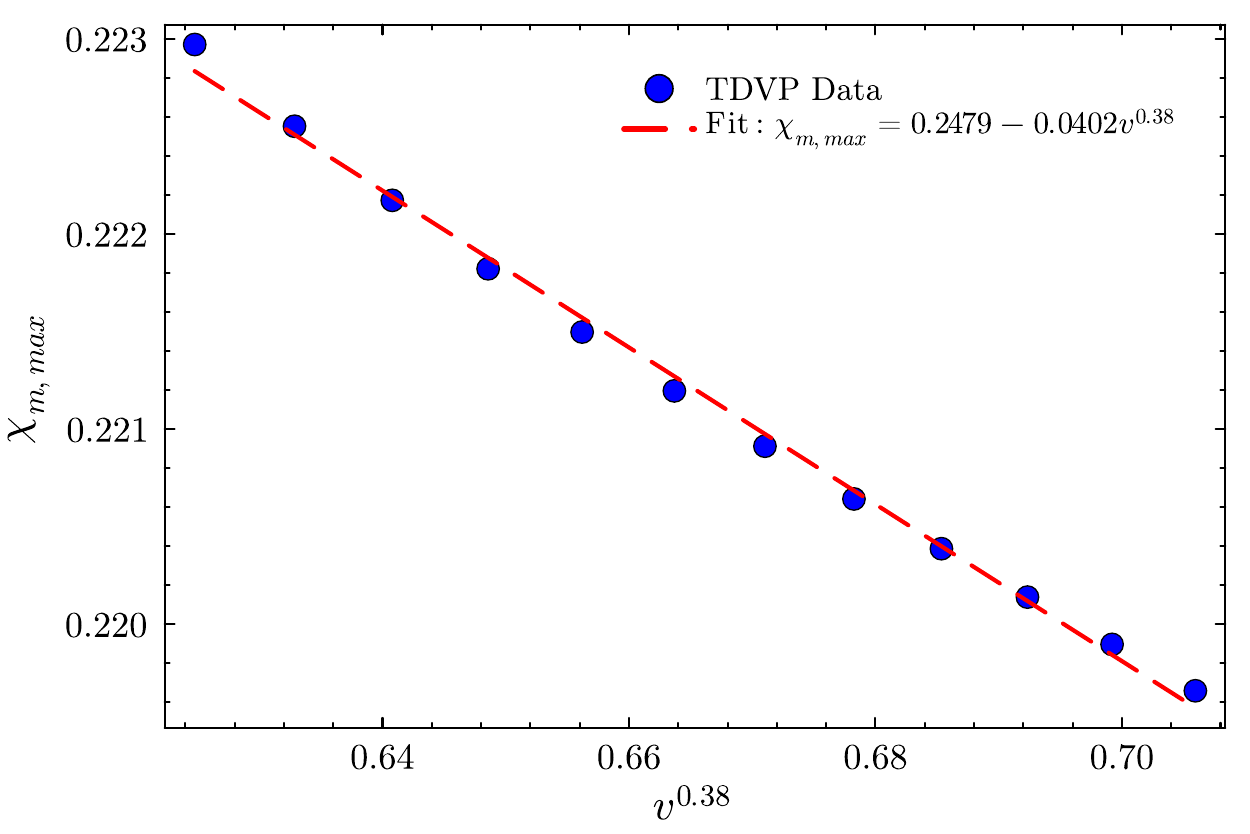}
    \caption{Nonequilibrium dynamical scaling of the ferromagnetic susceptibility in the NNN quantum Ising model, simulated via the TDVP method on a system with $N=259$, $h_x=0.125$, $J_1=1$, $J_2=1$, OBC. Assuming the dynamic transition is governed by the critical exponents of the PPXPP model ($z \approx 1.48, \nu \approx 0.70$), the scaling relation derived using adiabatic elimination predicts that the first dynamical peak $\chi_{m,\max}$ scales with the driving velocity as $v^{0.38}$. The numerical TDVP data successfully trace this predicted fractional linear relationship, yielding a fit of $\chi_{m,\max} = 0.2479 - 0.0402 v^{0.38}$. This supports the predicted response of the non-critical macroscopic background to the constrained critical modes.}
    \label{fig: fts_nnn_ising}
\end{figure}

Building upon the static scaling results obtained from adiabatic elimination, we proceed to investigate the nonequilibrium dynamical consequences in the NNN model. Following the same linear driving protocol and theoretical principles established in Sec.~\ref{sec: numerical}, we simulate the real-time evolution utilizing the TDVP method on a large-scale system with $N=259$, $h_x=0.125$, $J_1=1, J_2=1$.

For the dynamical transition within this constrained manifold, we assume the underlying Kibble-Zurek dynamics are governed by the critical exponents of the PPXPP model. Previous studies~\cite{Giudici2019prb} on the PPXPP model have numerically established these exponents to be $z \approx 1.48$ and $\nu \approx 0.70$. Governed by the dynamically frozen correlation length, the peak value of the ferromagnetic susceptibility is predicted to follow the FTS relation:
\begin{equation}
    \chi_{m,\max} = \chi_\infty - c v^p,
\end{equation}
where the scaling exponent $p$ is intrinsically determined by the critical exponents as $p = \frac{1 + 2z - 2/\nu}{z + 1/\nu}$. Substituting the specific PPXPP exponents into this relation yields a unique fractional power of $p \approx 0.38$.

As presented in Fig.~\ref{fig: fts_nnn_ising}, we extract the dynamical peaks $\chi_{m,\max}$ from the time-evolution trajectories for various driving velocities $v$. When plotted against the theoretically predicted scaling variable $v^{0.38}$, the TDVP data exhibit a linear dependence. The numerical fit gives $\chi_{m,\max} \approx 0.2479 - 0.0402 v^{0.38}$, which supports our analytical prediction. This agreement supports the use of adiabatic elimination to describe the dynamical scaling in both $\mathbb{Z}_2$ and $\mathbb{Z}_3$ settings considered here.

\subsection{Blume-Capel Model
\label{sec: BC model}}

\begin{figure*}
    \centering
    \includegraphics[width=1.0\linewidth]{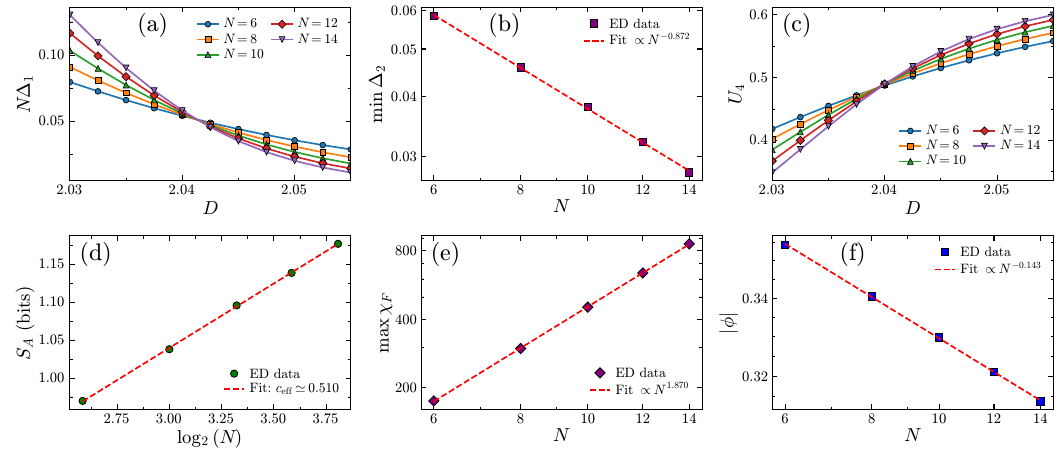}
    \caption{FSS verification of the emergent criticality in the superheated Blume-Capel model with $h_x=0.05$, $J=1$, PBC. ED is performed on the dynamically constrained metastable subspace. Because of the $3^N$ growth of the spin-1 Hilbert space, the system sizes are restricted to $N \in \{6, 8, 10, 12, 14\}$.
    (a, c) Universal crossings of the scaled intra-cluster energy gap $N^z \Delta_1$ and the Binder cumulant $U_4$ pinpoint the effective critical point at $D_c \approx 2.04$.
    (b, d, e, f) Power-law extractions for the critical modes. The fits for the minimum energy gap (b), the half-chain entanglement entropy (d), the maximum fidelity susceptibility (e), and the staggered order parameter (f) yield critical exponents $z \approx 0.872$, central charge $c \approx 0.510$, $2/\nu \approx 1.870$, and $\beta/\nu \approx 0.143$. Despite the anticipated finite-size corrections inherent to the $N \le 14$ limit, these numerical results support the theoretically predicted entropic collapse into the (1+1)D Ising universality class ($z=1, c=0.5, 2/\nu=2, \beta/\nu=0.125$).}
    \label{fig: fss_bc}
\end{figure*}

To further explore the applicability of our macroscopic field-theoretic framework, we now extend our analysis to the one-dimensional quantum BC model~\cite{blume1966PR, capel1966physica}. The microscopic Hamiltonian of the model is expressed using the standard spin-1 matrices $\tau^\alpha$:
\begin{equation}
    H_0 = -J \sum_j \tau_j^z \tau_{j+1}^z + D \sum_j (\tau_j^z)^2 - h_x \sum_j \tau_j^x,
\end{equation}
where $J>0$ is the ferromagnetic coupling, $D$ represents the single-ion anisotropy, and $h_x$ is the transverse field that drives the quantum fluctuations. The spin-1 matrices are
\begin{equation}
    \tau^z = \begin{pmatrix} 1 & 0 & 0 \\ 0 & 0 & 0 \\ 0 & 0 & -1 \end{pmatrix}, \quad \tau^x = \frac{1}{\sqrt{2}} \begin{pmatrix} 0 & 1 & 0 \\ 1 & 0 & 1 \\ 0 & 1 & 0 \end{pmatrix}. \nonumber
\end{equation}

The BC model is a paradigmatic system in statistical mechanics. At low transverse fields $h_x$, the system exhibits a prominent FOQPT between the ferromagnetic ordered phase ($\ket{\pm}$) and the paramagnetic phase ($\ket{0}$)~\cite{zierenberg2017EuPhyJourSp}. This FOQPT is famously governed by a $\phi^6$ effective Ginzburg-Landau field theory~\cite{griffiths1970prl}. Because of this intrinsic first-order nature, the model naturally hosts metastable states and corresponding quantum spinodal points in two distinct thermodynamic directions: the supercooled regime (where the paramagnetic $\ket{0}$ state is driven into the ferromagnetic phase) and the superheated regime (where the ordered $\ket{\pm}$ state is driven into the paramagnetic phase).

In this section, we specifically focus on the superheated scenario. The system is initially prepared in the fully polarized all-plus ferromagnetic state ($\ket{++\cdots+}$). By continuously increasing the parameter $D$ to drive the system across the FOQPT boundary, the all-plus state loses its global stability and becomes metastable. The quantum spinodal point is located at $D^\text{sp}=2J$ where the macroscopic metastability barrier vanishes—that is, where the energy cost of generating an isolated local excitation (e.g., flipping a single spin from $+$ to $0$) drops to zero.

At this specific spinodal point, while isolated excitations are energetically degenerate with the superheated metastable background, generating adjacent excitations is penalized by the ferromagnetic coupling $J$. This energy penalty dynamically decouples a constrained Hilbert subspace. To explicitly capture this dynamical restriction which blocks closely packed excitations deviating from the $+$ state, we introduce the following penalty interaction:
\begin{equation}
    H_\text{constraint} = \frac{U}{4} \sum_j (1 - \tau_j^z)(1 - \tau_{j+1}^z),
\end{equation}
where $U$ acts as the massive energy scale gapping out the forbidden configurations.

To construct the corresponding field theory, we perform the quantum-to-classical mapping. The discrete spin-1 matrices are mapped into classical scalar variables $S_j$. The unconstrained Hamiltonian and the dynamical constraint thus take their classical forms:
\begin{align}
    &\begin{aligned}
        H_0 = &-\epsilon J \sum_{\braket{ij}_x} S_i S_{j} - K^{(1)}_\tau \sum_{\braket{ij}_\tau} S_i S_{j} \\
        &- K^{(2)}_\tau \sum_{\braket{ij}_\tau} S_i^2 S_{j}^2 + (\epsilon D - L_\tau) \sum_j S_j^2,
    \end{aligned} \\
    &H_\text{constraint} = \frac{\epsilon U}{4} \sum_{\braket{ij}_x} (1 - S_i)(1 - S_{j}),
\end{align}
where $\epsilon$ is the size of the time slice for the quantum-to-classical mapping. The coupling constants are defined as $K^{(1)}_\tau = \ln \coth(\epsilon h_x / 2)$, $K^{(2)}_\tau = \ln \coth(\epsilon h_x)$, and $L_\tau = 2 \ln \left( \tanh(\epsilon h_x) / \sqrt{2} \right)$. Additionally, $\braket{ij}_x$ and $\braket{ij}_\tau$ refer to the nearest neighbors in the real space and imaginary time directions, respectively.

Unlike the spin-$1/2$ systems where a single local variable suffices, the spin-$1$ nature of the BC model requires two independent fields per site to fully parameterize the local three-level probability distribution: the local magnetization $S_i$ and the local quadrupolar moment $S_i^2$. To capture the emergent $\mathbb{Z}_2$ translational symmetry driven by the non-adjacent constraint, we decompose both local variables into uniform background fields ($m, q$) and staggered ones ($\phi_m, \phi_q$):
\begin{align}
    S_j &\approx m(x_j) + e^{iQ \cdot x_j} \phi_m(x_j), \\
    S_j^2 &\approx q(x_j) + e^{iQ \cdot x_j} \phi_q(x_j),
\end{align}
where $Q = (\pi, 0)$ is the wavevector describing the staggered mode for the real space direction.

As defined above, in the continuum limit, the entropic energy is $V_{\mathrm{loc}} = k_B T\sum_\alpha p_\alpha \ln p_\alpha$. Based on the local probabilities of the three spin states ($p_+$, $p_-$, and $p_0$), where $p_+ = (S_j^2 + S_j)/2$, $p_- = (S_j^2 - S_j)/2$, and $p_0 = 1 - S_j^2$, the entropic energy is formulated as:
\begin{equation}
\begin{aligned}
    V_{\mathrm{loc}} = &\bigg[\frac{S_j^2 + S_j}{2} \ln \left(\frac{S_j^2 + S_j}{2}\right) \\
    &+ (1 - S_j^2) \ln(1 - S_j^2)\\
    &+ \frac{S_j^2 - S_j}{2} \ln \left(\frac{S_j^2 - S_j}{2}\right) \bigg] \cdot k_B T. \\
\end{aligned}
\end{equation}

By averaging $V_{\mathrm{loc}}$ over adjacent even and odd sites within a unit cell, we can separate the macroscopic backgrounds from the critical fluctuations. Expanding $V_{\mathrm{loc}}$ around the uniform backgrounds $m$ and $q$ up to the second order in the staggered fields yields the effective staggered restoring potential:
\begin{equation} \label{eq: BC_staggered_V}
    V_{\mathrm{loc}} \approx \frac{1}{2} \left[ \frac{\partial^2 V_{\mathrm{loc}}}{\partial m^2} \phi_m^2 + \frac{\partial^2 V_{\mathrm{loc}}}{\partial q^2} \phi_q^2 + 2 \frac{\partial^2 V_{\mathrm{loc}}}{\partial m \partial q} \phi_m \phi_q \right].
\end{equation}

Evaluating the second derivatives of $V_{\mathrm{loc}}$ explicitly, we can define the matrix elements of this quadratic restoring potential as $A$, $B$, and $C$:
\begin{align}
    A &\equiv \frac{\partial^2 V_{\mathrm{loc}}}{\partial m^2} = k_B T \left[ \frac{1}{2(q+m)} + \frac{1}{2(q-m)} \right], \\
    B &\equiv \frac{\partial^2 V_{\mathrm{loc}}}{\partial q^2} = k_B T \left[ \frac{1}{2(q+m)} + \frac{1}{2(q-m)} + \frac{1}{1-q} \right], \\
    C &\equiv \frac{\partial^2 V_{\mathrm{loc}}}{\partial m \partial q} = k_B T \left[ \frac{1}{2(q+m)} - \frac{1}{2(q-m)} \right].
\end{align}
Absorbing the energetic contributions from the background Hamiltonian and the dynamical constraint into this staggered sector, the total quadratic free energy density $f^{(2)}$ can be cast into a symmetric matrix form:
\begin{equation}
    f^{(2)} = \frac{1}{2} \begin{pmatrix} \phi_m & \phi_q \end{pmatrix}
    \begin{pmatrix} A + 2J - U/2 & C \\ C & B \end{pmatrix}
    \begin{pmatrix} \phi_m \\ \phi_q \end{pmatrix}.
\end{equation}

We consider the specific superheated scenario, where the system is initially prepared in the fully polarized state $\ket{+}$. In this regime, the macroscopic uniform backgrounds approach the state boundary, i.e., $q \to 1$ and $m \to 1$. Physically, local excitations from this fully polarized background are dominated by transitions to the $\ket{0}$ state, while transitions to the $\ket{-}$ state incur a significantly larger energy penalty and are heavily suppressed. This physical hierarchy dictates that the microscopic probability of occupying the $\ket{-}$ state vanishes much faster than that of the $\ket{0}$ state, yielding the asymptotic relation $(q-m) \ll (1-q)$. Consequently, the terms containing $(q-m)$ in the denominators of $A$, $B$, and $C$ diverge much more strongly than the $(1-q)$ term. In this extreme limit, this divergent entropic term overwhelmingly dominates the behavior of the matrix, scaling asymptotically as:
\begin{equation}
    \sim \frac{k_B T}{2(q-m)} \begin{pmatrix} 1 & -1 \\ -1 & 1 \end{pmatrix}. \nonumber
\end{equation}
Because the total physical free energy of the system must remain finite, the system is forbidden from occupying states that would cause this term to blow up. Therefore, the only physically permissible possibility is that the staggered fluctuations must reside within the null space of this divergent matrix:
\begin{equation}
    \begin{pmatrix} 1 & -1 \\ -1 & 1 \end{pmatrix} \begin{pmatrix} \phi_m \\ \phi_q \end{pmatrix} = 0 \implies \phi_m - \phi_q = 0.
\end{equation}

Thus, the staggered magnetization and the staggered quadrupolar moment are forced to be identical, $\phi_m = \phi_q$. These two seemingly independent degrees of freedom collapse into a single unified critical staggered mode, which we hereafter denote uniformly as $\phi$.

By substituting this constraint ($\phi_m = \phi_q = \phi$) back into the full free energy functional, the quadratic matrix degenerates into a single mass term for $\phi$. Finally, we perform adiabatic elimination of the remaining massive uniform backgrounds by imposing $\partial f / \partial m = 0$ and $\partial f / \partial q = 0$. Within this approximation, the resulting effective field theory depends only on $\phi$:
\begin{equation}
    f_{\text{eff}}(\phi) = c_x (\nabla \phi)^2 + c_\tau (\partial_\tau \phi)^2 + \frac{1}{2} r_{\phi, \text{eff}} \phi^2 + \frac{1}{4} u_{\phi, \text{eff}} \phi^4.
\end{equation}
This derivation indicates that despite the initial complexity of the spin-1 parameter space and the original $\phi^6$ nature of the model, the constrained criticality at the superheated quantum spinodal point maps onto a simple scalar $\phi^4$ theory, corresponding to the (1+1)D Ising universality class.

To numerically verify this criticality, we perform ED on the quantum BC model. Similar to the procedures for previous models, we track the isolated high-energy cluster associated with the superheated metastable branch across varying system sizes. Within this dense energy manifold, certain spurious states heavily dominated by configurations including $\ket{-}$ may mix in. However, because these irrelevant states are separated from our target critical levels by a distinct energy gap, we can unambiguously distinguish and filter them out by analyzing the compositions of their exact eigenvectors.

Due to the spin-1 nature of the model, the Hilbert space dimension grows exponentially as $3^N$, which heavily restricts our exact numerical access to relatively small system sizes ($N \in \{6, 8, 10, 12, 14\}$). Despite these size limitations, the FSS behaviors within the dynamically constrained subspace provide evidence supporting our theoretical predictions. As shown in Fig.~\ref{fig: fss_bc}(a) and (c), the effective critical point is successfully pinpointed at $D_c/J \approx 2.04$ by the scale-invariant crossings of the scaled intra-cluster energy gap $N^z \Delta_1$ and the staggered Binder cumulant $U_4$.

At this emergent critical threshold, we systematically extract the critical exponents [Fig.~\ref{fig: fss_bc}(b, d-f)]. The FSS fits for the minimum energy gap $\min(\Delta_2)$, the half-chain entanglement entropy $S_A$, the maximum fidelity susceptibility $\max \chi_F$, and the staggered order parameter $\phi$ yield $z \approx 0.872$, a central charge $c \approx 0.510$, $2/\nu \approx 1.870$, and $\beta/\nu \approx 0.143$, respectively.

Given the limited system sizes ($N \le 14$), sub-leading crossover corrections are expected. Nevertheless, these extracted exponents are in proximity to the exact (1+1)D Ising theoretical values ($z=1$, $c=0.5$, $2/\nu=2$, and $\beta/\nu=0.125$)~\cite{onsager1944PhyRev, yang1952PhyRev, belavin1984NuclearPhyB}. These numerical results support our theoretical interpretation: the complex constraint in the macroscopic spin-1 system undergoes an entropic dimension reduction, smoothly collapsing the original $\phi^6$ spinodal criticality directly into the standard scalar $\phi^4$ universality class.

\bibliography{ref}

\end{document}